\pdfoutput=1
\documentclass[preprint,12pt]{elsarticle}
\biboptions{numbers,sort&compress}
\usepackage{amssymb,amsmath,booktabs,graphicx,xcolor,multirow}
\usepackage{algorithm,algpseudocode}
\usepackage[hidelinks]{hyperref}

\journal{Applied Energy}
\begin{document}

\begin{frontmatter}
\title{Tracked Site Adaptation of a Time-Series Foundation Model for Short-Term Forecasting of AI Data Center Training Loads}
\author[a]{Muhammad Haseeb Arshad\corref{cor}}
\ead{marshad4@ualberta.ca}
\cortext[cor]{Corresponding author.}
\affiliation[a]{organization={Department of Electrical and Computer Engineering, University of Alberta}, addressline={11th Floor, Donadeo Innovation Centre for Engineering, 9211 116 Street NW}, city={Edmonton}, state={Alberta}, postcode={T6G~1H9}, country={Canada}}
\begin{abstract}
The power of an artificial intelligence (AI) training job switches between two levels within seconds, so on-site generation and storage need a forecast of the next minute. Forecasters trained on site data cannot serve a new site, and a pretrained time-series foundation model does not improve as the site logs runs. This paper proposes tracked site adaptation (TSA), a probabilistic forecaster that works from the first day of a site and improves as runs are logged. TSA trains a low-rank adapter of the foundation model Chronos-2 on finished runs. A dial scales the adapter from 0 (zero-shot) to 1 (full adapter), and a tracker sets the dial from the recent forecast loss. On 41 runs of two workloads, TSA lowered the normalised mean absolute error by 42\% against zero-shot Chronos-2 and by 53\% against the best of five site-trained networks, and was better than zero-shot on every run. One past run per workload already lowered the error by 11\%. On a workload absent from the site record, plain fine-tuning was 68\% worse than zero-shot, whereas TSA stayed within 3.2\%. To cover 95\% of forecast errors, TSA held a power reserve of 4.5\% of mean power for the next 30~s, against 10.4\% for zero-shot, and 6.2\% for generation scheduled 30~s ahead, against 34.0\% for the best rule without a forecast. The mean dial of a finished job shows when to retrain, which cut the fits over 25 jobs from 25 to 9.
\end{abstract}

\end{frontmatter}

\section{Introduction}\label{sec:intro}

Large artificial intelligence (AI) models are trained in synchronous steps, and the power of a training job rises and falls with them \citep{choukse2025power}. A multi-node fine-tuning job steps five to six times a minute between levels 17 to 23\% apart \citep{vercellino2026measurement}, and the North American Electric Reliability Corporation (NERC) reports rapid fluctuations during training and checkpointing \citep{nerc2025largeloads}. Campuses are planned at hundreds of megawatts, so these fluctuations affect both the grid and the on-site supply. In a single-bus model of a Texas-sized system, a campus of 0.4 to 0.7~GW with such a load moves the frequency to the governor deadband \citep{arshad2026impact}. The fluctuations can be reduced by software and graphics processing unit (GPU) power smoothing \citep{choukse2025power}, active power buffers \citep{gu2026active} or grid-forming storage \citep{ross2026gridforming}, and data centers may also provide frequency support \citep{ren2026grid}. Campuses with their own gas turbines need batteries because the turbines follow the load slowly \citep{haggi2026resilient,ghosh2026phased}. All of these methods act within seconds to minutes and can use a probabilistic forecast 30 to 60~s ahead.

Existing forecasters of GPU and data-center power are trained on data from the system they forecast. \citet{mughees2025short} combined long short-term memory (LSTM), gated recurrent unit (GRU) and convolutional networks for short-term GPU power, \citet{saleh2026physics} added a thermal term to DLinear for horizons of 5 to 80~min, and \citet{wang2026deployment} distilled a compact student model for rolling forecasts on MIT Supercloud data. \citet{oztop2026practical} predicted one average power per job from scheduler logs. A new campus has none of these data, and public measurements of multi-node training power are too few \citep{vercellino2026measurement,newkirk2025empirically} to train a model at one site and use it at another.

Time-series foundation models such as Chronos, TimesFM, Moirai and TiRex are pretrained on large collections of series and forecast a new series without training, which is called zero-shot forecasting \citep{ansari2024chronos,das2023timesfm,woo2024moirai,auer2025tirex}. On electricity load, zero-shot Chronos beat nine baselines on five datasets at horizons of 1 to 48~h \citep{liao2024zeroshot}, foundation models matched Transformers trained from scratch on household load \citep{meyer2025household}, and four were benchmarked on hourly system load \citep{simeone2026ercot}. None of these studies tests the two-level power of a training job at 1~s resolution. A foundation model is also the same at every site and does not learn from the runs that a campus logs.

Low-rank adaptation (LoRA) fine-tunes a foundation model by training a small set of added weights while the pretrained weights stay fixed \citep{hu2022lora}. The evidence on its value is mixed. Fine-tuning helped Lag-Llama on unseen data \citep{rasul2023lagllama}, a net-zero energy building \citep{park2025building} and the charging load of 275 electric-vehicle stations \citep{li2026evcharging}, but rarely helped over zero-shot use on 30 benchmark datasets \citep{tanjerome2026breakeven}. In computer vision, zero-shot and fine-tuned weights have been interpolated with a coefficient fixed before deployment \citep{wortsman2022robust}, and test-time adaptation updates the weights of a forecaster by gradient steps while it runs \citep{kim2025tafas}. A site that logs its runs one at a time has a different problem. Its record is too short for adaptation at first, and the adapter can be worse than the pretrained model when a new kind of job arrives. This is not known before the job runs, so the choice has to be made during the job from the forecast error. Existing studies use the model zero-shot or fine-tune it once, and give no rule for how far to trust the adapter on a running job or when to retrain it.

Three gaps remain. 1) Zero-shot foundation models have not been compared with site-trained networks on measured multi-node training power at 1~s resolution. 2) No forecaster of this load works at a site without data, improves as runs are logged and is protected when the adapter was trained on too few runs or on other workloads. 3) It is not known how the benefit of site data grows with the number of past runs or how often the adapter must be retrained.

Fig.~\ref{fig:arch} outlines how this paper addresses these gaps. To the best of the author's knowledge, it is the first work to forecast the power of AI training jobs with a time-series foundation model, and the first in load forecasting to set the scale of a low-rank update online from the forecast loss. Its contributions are as follows.
\begin{itemize}
  \item Tracked site adaptation (TSA) is proposed. A dial scales the low-rank site adapter of one foundation model, Chronos-2, and a tracker sets the dial online from the recent forecast loss, without any trained weights.
  \item On a benchmark of 41 measured training runs, TSA lowers the error of zero-shot Chronos-2 by 42.0\%, with a lower error on every run, and that of the best of five site-trained networks by 52.6\%.
  \item TSA gains 10.8\% with one past run per workload and 45.6\% with 16. On an unseen workload, where plain fine-tuning is 68.2\% worse than zero-shot, TSA stays within 3.2\%.
  \item One forecast sets the power reserve for fast storage and for on-site generation. At 95\% coverage and with a full record, TSA holds 56.8\% less reserve than zero-shot for the next 30~s and 81.8\% less than the best rule without a forecast for generation scheduled 30~s ahead.
  \item The mean dial of a finished job shows when to retrain, which reduces the fits over 25 jobs from 25 to 9.
\end{itemize}
Section~\ref{sec:problem} states the problem, Section~\ref{sec:method} presents TSA, Section~\ref{sec:nlr} reports the benchmark on the runs of the National Laboratory of the Rockies (NLR), Section~\ref{sec:second} applies TSA to a second system, Section~\ref{sec:limits} gives the limitations and Section~\ref{sec:conclusion} concludes the paper.

\section{Problem formulation}\label{sec:problem}

Let $y_1, y_2, \dots$ be the power of one training job sampled every 1~s. At a forecast origin $t$ a model receives the history $\mathbf{x}_t=(y_{t-L+1},\dots,y_t)$ of the last $L=512$~s and returns nine quantiles for each of the next $H=60$~s,
\begin{equation}
\mathbf{q}_t=\big\{q_{t,h,k}\big\}, \qquad h=1,\dots,H, \quad k=1,\dots,9,
\label{eq:task}
\end{equation}
where $q_{t,h,k}$ is the forecast of $y_{t+h}$ at level $\tau_k=k/10$. The median is the point forecast, and the band from the 0.1 to the 0.9 quantile is the nominal 80\% interval. A model receives only the history, not the workload or the number of nodes, because the operator of a site leased to one tenant measures the power but often has no scheduler data. Each series is the power of one synchronous job, whose nodes step together, as when the tenant trains one large model on the whole cluster.

A forecast is scored with the pinball loss \citep{koenker1978regression}, which for a target $y$ and a forecast $q$ at level $\tau$ is
\begin{equation}
\rho_{\tau}(y,q) = \max\!\big(\tau\,(y-q),\ (\tau-1)\,(y-q)\big).
\label{eq:pinball}
\end{equation}

Besides the history, a forecaster can use the site record $\mathcal{R}$, the power series of the jobs that have finished at the site. Three cases are possible. With no record ($\mathcal{R}=\emptyset$), as on the first day of a new campus, only a pretrained model can forecast. A short record shows how the jobs of the site behave but is too small to adapt a model safely. A full record of tens of runs is enough for adaptation, but a job of a new workload may still arrive. The forecast $\mathbf{q}_t$ should therefore improve as $\mathcal{R}$ grows and return to the pretrained model where the record does not help.

\section{Tracked site adaptation}\label{sec:method}

\subsection{Overview}\label{sec:overview}

\begin{figure}[htbp]
\centering
\includegraphics[width=\linewidth]{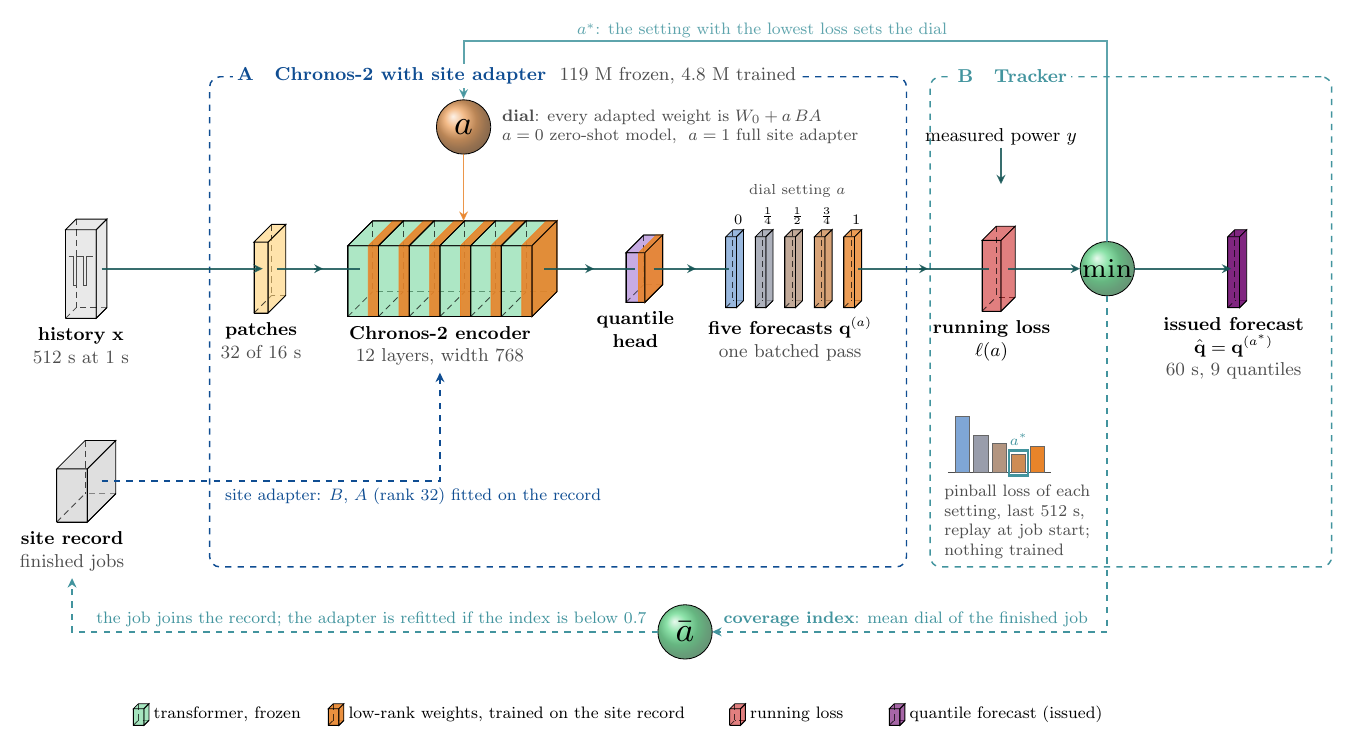}
\caption{Tracked site adaptation (TSA). A: Chronos-2 with the site adapter forecasts at five dial settings. B: the tracker issues the setting with the lowest recent loss, and the mean dial of a finished job triggers retraining.}
\label{fig:arch}
\end{figure}

TSA handles the three cases with one network (Fig.~\ref{fig:arch}): a pretrained foundation model with a low-rank site adapter whose update is multiplied by a dial $a$. At $a=0$ the network is the zero-shot model, at $a=1$ it is the full adapter, and the settings between apply part of the adaptation. The network forecasts at five settings in one pass, and a tracker issues the forecast of the setting with the lowest recent loss on the running job. The dial therefore stays low when the record does not cover the job and rises when it does. The mean dial of a finished job is called the coverage index, and the adapter is retrained only when this index is low.

\subsection{Zero-shot forecaster}\label{sec:zeroshot}

The pretrained model is Chronos-2 \citep{ansari2025chronos2}, a transformer encoder with 12 layers, a width of 768 and 119.5 million parameters. The history is cut into 32 patches of 16~s, and an output layer returns the quantiles of Eq.~\eqref{eq:task}. Attention across the series of a batch is switched off, so every window is forecast on its own.

\subsection{Site adapter}\label{sec:adapter}

The site adapter is trained by LoRA \citep{hu2022lora}, which leaves a pretrained weight matrix $W_0$ fixed and adds a product of two narrow matrices to it. With the dial, an adapted weight matrix is
\begin{equation}
W(a) = W_0 + a\,\frac{\alpha}{r}\,BA, \qquad B\in\mathbb{R}^{d\times r},\quad A\in\mathbb{R}^{r\times d'},
\label{eq:lora}
\end{equation}
where $r$ is the rank and $\alpha$ a fixed scale. Only $A$ and $B$ are trained, at $a=1$. With $r=32$ and $\alpha=64$ on the query, key, value and output projections of every self-attention layer and on the output layer, the adapter has 4.83 million trained weights, 4.0\% of Chronos-2.

Training windows of up to 512~s of history and 60~s of target are drawn at random from the first 80\% of every run in $\mathcal{R}$. The loss is the pinball loss of Eq.~\eqref{eq:pinball} summed over the nine levels, as in the pretraining of Chronos-2. The optimiser is AdamW \citep{loshchilov2019adamw} with batches of 32 windows and a learning rate of $10^{-4}$ that decays linearly to zero over 4,000 steps, in 32-bit precision. Every 200 steps the loss is computed on up to 256 windows from the last 20\% of the runs, and the best weights are kept.

\subsection{Tracker}\label{sec:tracker}

Let $\mathcal{A}=\{0, 0.25, 0.5, 0.75, 1\}$ be the settings of the dial and $\mathbf{q}^{(a)}_t$ the forecast with the weights $W(a)$ of Eq.~\eqref{eq:lora}. The five forecasts differ only in the scale of the low-rank term and are computed in one batched pass, with the history repeated once per setting and each row carrying its own $a$.

A forecast made at origin $s$ is fully observed at $s+H$. At origin $t$ the tracker sums the pinball loss of each setting over the set $\mathcal{S}_t$ of origins of the same job with $t-H-M< s\le t-H$, where $M=512$~s is its memory,
\begin{equation}
\ell_t(a) = \sum_{s\in\mathcal{S}_t}\ \sum_{h=1}^{H}\ \sum_{k=1}^{9} \rho_{\tau_k}\!\big(y_{s+h},\,q^{(a)}_{s,h,k}\big), \qquad a\in\mathcal{A}.
\label{eq:loss}
\end{equation}
The issued forecast is that of the setting with the lowest loss,
\begin{equation}
\hat{\mathbf{q}}_t = \mathbf{q}^{(a^{*}_t)}_t, \qquad a^{*}_t = \arg\min_{a\in\mathcal{A}}\ \ell_t(a),
\label{eq:tracker}
\end{equation}
where ties go to the lower setting and $a^{*}_t=0$ when $\mathcal{S}_t$ is empty. This is a follow-the-leader rule over a sliding window, as in prediction with expert advice \citep{cesabianchi2006prediction}, with five settings of one network as the experts. All nine quantiles come from one setting.

When the first forecast of a job is made, 512~s into it, $\mathcal{S}_t$ is still empty. The network therefore also forecasts from earlier origins, every 30~s from 152~s to 482~s, with the shorter history available at each. These replayed forecasts enter $\mathcal{S}_t$, so the dial can be set from the first forecast. A site can also use them during start-up. The first one is fully observed at 212~s, so TSA is zero-shot from 152 to 212~s and tracked after that. Before 152~s a simple rule is needed, such as holding the last measured power.

For a finished job $j$ with forecast origins $\mathcal{T}_j$, the coverage index is the mean dial that the tracker chose,
\begin{equation}
c_j = \frac{1}{|\mathcal{T}_j|}\sum_{t\in\mathcal{T}_j} a^{*}_t .
\label{eq:index}
\end{equation}
The index is near 1 when the adapter beat the pretrained model throughout the job and low when it did not.

\subsection{Workflow}\label{sec:workflow}

Algorithm~\ref{alg:tsa} gives the procedure. Each job is forecast with the current adapter, or with the pretrained model before one exists. A finished job joins the record, and the adapter is refitted on the whole record only if the coverage index of the job is below $\theta=0.7$ ($c_j=0$ when there was no adapter).

\begin{algorithm}[htbp]
\caption{Tracked site adaptation at one site}\label{alg:tsa}
\begin{algorithmic}[1]
\State $\mathcal{R}\gets\emptyset$; no adapter ($B=0$ in Eq.~\eqref{eq:lora})
\For{each job $j$ of the site}
  \For{each forecast origin $t$ of job $j$}
    \State compute $\mathbf{q}^{(a)}_t$ for all $a\in\mathcal{A}$ in one pass \Comment{Section~\ref{sec:tracker}}
    \State update $\ell_t(a)$ from observed forecasts and replay \Comment{Eq.~\eqref{eq:loss}}
    \State issue $\hat{\mathbf{q}}_t=\mathbf{q}^{(a^{*}_t)}_t$ \Comment{Eq.~\eqref{eq:tracker}}
  \EndFor
  \State $c_j\gets$ mean of $a^{*}_t$ over the job \Comment{Eq.~\eqref{eq:index}}
  \State $\mathcal{R}\gets\mathcal{R}\cup\{j\}$
  \If{$c_j<\theta$}
    \State refit $A$, $B$ on $\mathcal{R}$ \Comment{Section~\ref{sec:adapter}}
  \EndIf
\EndFor
\end{algorithmic}
\end{algorithm}

\section{Case study I: NLR benchmark}\label{sec:nlr}

\subsection{Data, benchmarks, metrics and implementation}\label{sec:setup}

\begin{figure}[htbp]
\centering
\includegraphics[width=\linewidth]{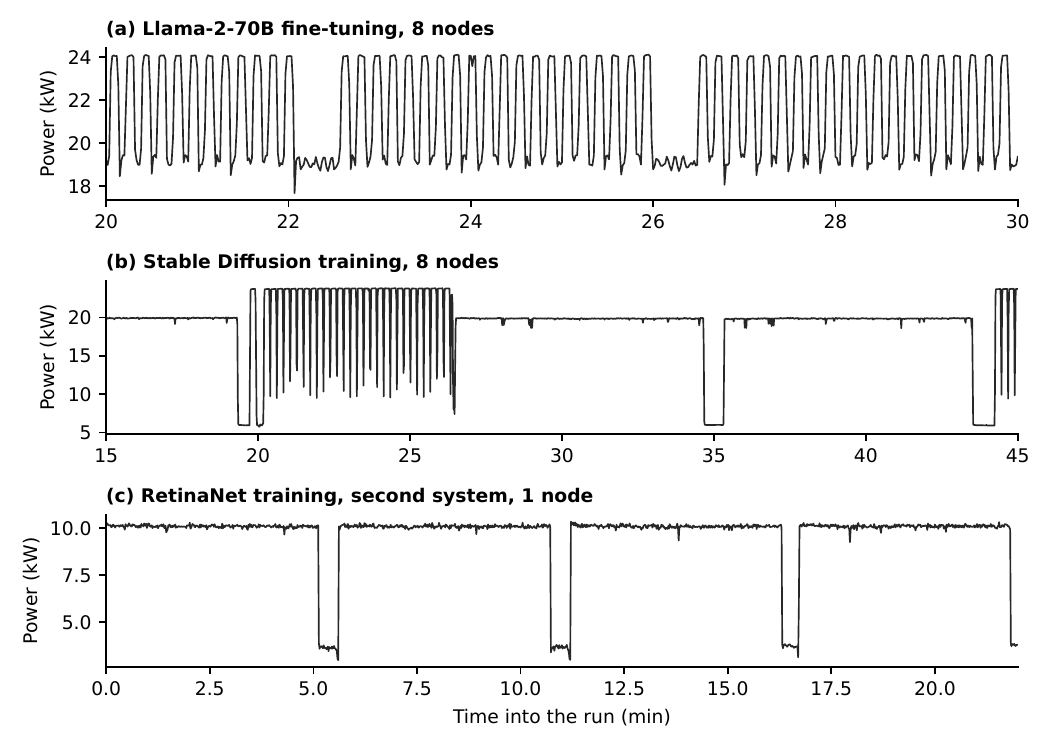}
\caption{Measured power of (a) Llama-2-70B fine-tuning and (b) Stable Diffusion training on 8 nodes, and (c) RetinaNet training on the second system.}
\label{fig:workloads}
\end{figure}

The benchmark uses the 41 training runs on NVIDIA H100 nodes in the generative-AI power dataset of NLR \citep{vercellino2026measurement,vercellino2026dataset}: 21 runs of Llama-2-70B fine-tuning and 20 of Stable Diffusion training, each on 2, 4, 8 or 16 nodes (Table~\ref{tab:data}). Each run is one power series sampled at 0.2~s, resampled to 1~s, and lasts 23~min to 4.2~h (median 57~min). The Llama runs oscillate five to six times a minute between levels 17 to 23\% apart. The Stable Diffusion runs spend 67 to 90\% of the time on a plateau and drop by up to 83\% of it, 0.6 to 2.9 times a minute, at irregular times (Fig.~\ref{fig:workloads}).

\begin{table}[htbp]
\centering
\caption{Measured training runs.}
\label{tab:data}
\footnotesize
\setlength{\tabcolsep}{3pt}
\begin{tabular}{llllll}
\toprule
Source & Workload & Nodes & Runs & Sampling & Run length \\
\midrule
NLR & Llama-2-70B fine-tuning & 2, 4, 8, 16 & 21 & 0.2~s & 34--97~min \\
NLR & Stable Diffusion training & 2, 4, 8, 16 & 20 & 0.2~s & 23~min--4.2~h \\
Lenovo (MLPerf) & RetinaNet training & 1 & 5 & 1~s & 22~min \\
\bottomrule
\end{tabular}
\end{table}

The runs were split into five folds balanced by workload and node count. Each fold served once as the test set, with the next fold for validation and the remaining three, about 25 runs, as the site record. Test forecasts start 512~s into a run and are made every 60~s, which gives 2,921 windows (956 Llama, 1,965 Stable Diffusion), and validation forecasts every 30~s. The workloads of the test runs are in the record here. An unseen workload is tested in Section~\ref{sec:unseen}.

Chronos-2 and TiRex \citep{auer2025tirex} were used zero-shot. Five networks were trained on the site record: a GRU \citep{cho2014gru} and an LSTM \citep{hochreiter1997lstm} with 2 layers of 128 units, a one-dimensional convolutional network (1D-CNN) \citep{bai2018tcn} with 5 dilated layers of 64 channels, DLinear \citep{zeng2022dlinear}, and PatchTST \citep{nie2023patchtst} with patch length 16, stride 8, 3 layers and width 128. They were trained with the pinball loss on the nine quantiles for 2,000 steps, using AdamW with weight decay $10^{-4}$, batches of 256 windows, a cosine schedule and gradient clipping at 1. The learning rate (between $10^{-3}$ and $3\times10^{-4}$) and the weights were chosen on the validation fold. The simple baselines are persistence and a seasonal naive forecast, which repeats the last cycle at the autocorrelation peak between 4 and 256~s. Every model received the same 512~s of history, and the tracker of TSA also uses the errors of its earlier forecasts on the running job.

The point error is the normalised mean absolute error (nMAE), the summed absolute error of the median over the summed absolute targets. Quantiles are scored with the weighted quantile loss (WQL), twice the pinball loss averaged over the nine levels and normalised the same way. Before WQL and coverage are computed, the quantiles of every model are recalibrated on the validation fold by split-conformal prediction \citep{romano2019cqr}, which shifts each level except the median by one constant to match its nominal coverage. Differences between models are relative changes of the pooled absolute error, with 95\% intervals from 2,000 bootstrap resamples of whole runs, and are called significant when the interval excludes zero.

Table~\ref{tab:settings} lists the settings of TSA. In the benchmark the adapter was fitted on whole runs of the record folds and its weights were selected on 256 validation windows, so it used the same data as the trained networks. Each trained model was fitted with three seeds, and its errors are averaged. The rank, the learning rate and the tracker settings were fixed on the validation folds, which also serve the studies of Sections~\ref{sec:ablation} and \ref{sec:cost}. Within a split, no setting, checkpoint or recalibration constant was chosen on its test runs, and the second system (Section~\ref{sec:second}) was forecast with the settings unchanged.

\begin{table}[htbp]
\centering
\caption{Settings of TSA.}
\label{tab:settings}
\footnotesize
\setlength{\tabcolsep}{3pt}
\begin{tabular}{ll}
\toprule
Setting & Value \\
\midrule
Pretrained model & Chronos-2, 119.5 M weights, frozen \\
History / horizon / quantile levels & 512~s / 60~s / 0.1 to 0.9 \\
LoRA rank $r$ / scale $\alpha$ & 32 / 64 \\
Adapted layers & self-attention query, key, value, output; output layer \\
Trained weights & 4.83 M \\
Optimiser, learning rate & AdamW, $10^{-4}$ with linear decay, 32-bit precision \\
Steps / batch size & up to 4,000 / 32 windows \\
Checkpoint & lowest loss on held-out windows, every 200 steps \\
Dial settings $\mathcal{A}$ & 0, 0.25, 0.5, 0.75, 1 \\
Tracker memory & 512~s \\
Replay origins & every 30~s from 152~s to 482~s \\
Retraining threshold $\theta$ & 0.7 \\
\bottomrule
\end{tabular}
\end{table}

\subsection{Full record}\label{sec:main}

Without any site data, Chronos-2 has a lower nMAE than all five networks trained on about 25 site runs (Table~\ref{tab:main}). It reaches 4.93\%, against 6.03\% for the GRU, the best of the five. TiRex is also better than these networks, at 5.70\%. The seasonal naive forecast reaches 6.44\% and persistence 12.73\%.

\begin{table}[htbp]
\centering
\caption{Forecast error on the NLR benchmark (41 runs, 2,921 test windows). Diff.: Stable Diffusion; Cov.: coverage of the 80\% interval. Last column: change of nMAE with TSA (95\% interval). Best in bold.}
\label{tab:main}
\scriptsize
\setlength{\tabcolsep}{2pt}
\begin{tabular}{lrrrrrl}
\toprule
 & \multicolumn{3}{c}{nMAE (\%)} & WQL & Cov. & Change with \\
Model & Llama & Diff. & All & (\%) & (\%) & TSA (\%) \\
\midrule
Persistence & 11.26 & 13.92 & 12.73 & -- & -- & $-$77.6 ($-$81.2, $-$73.9) \\
Seasonal naive & 3.70 & 8.66 & 6.44 & -- & -- & $-$55.7 ($-$61.2, $-$49.7) \\
\midrule
Chronos-2 (zero-shot) & 2.41 & 6.95 & 4.93 & 4.36 & 79.9 & $-$42.0 ($-$48.0, $-$35.9) \\
TiRex (zero-shot) & 3.50 & 7.48 & 5.70 & 4.92 & 80.0 & $-$49.9 ($-$56.0, $-$43.6) \\
\midrule
GRU & 3.61 & 7.97 & 6.03 & 5.24 & 79.6 & $-$52.6 ($-$60.3, $-$41.9) \\
LSTM & 3.63 & 8.12 & 6.12 & 5.31 & 79.0 & $-$53.3 ($-$60.3, $-$43.8) \\
1D-CNN & 4.02 & 8.50 & 6.50 & 5.41 & 79.8 & $-$56.1 ($-$63.0, $-$46.7) \\
DLinear & 6.03 & 10.39 & 8.44 & 7.28 & 79.7 & $-$66.2 ($-$69.8, $-$61.9) \\
PatchTST & 4.37 & 8.62 & 6.72 & 5.56 & 79.5 & $-$57.5 ($-$63.6, $-$48.8) \\
\midrule
TSA (proposed) & \textbf{1.42} & \textbf{4.02} & \textbf{2.86} & \textbf{2.41} & 80.0 &  \\
\bottomrule
\end{tabular}
\end{table}

TSA has the lowest error in every error column of Table~\ref{tab:main}. Its nMAE of 2.86\% is 42.0\% below Chronos-2 (95\% interval 35.9 to 48.0\%), 49.9\% below TiRex and 52.6\% below the GRU, and its WQL is 44.7\% (38.8 to 50.6\%) below that of Chronos-2. After recalibration the 80\% interval of every model covers 79.0 to 80.0\% of the test targets. When the same tracker selects between zero-shot Chronos-2 and the GRU, the nMAE is 4.59\%. TSA is 37.8\% (32.1 to 43.4\%) below this value, so most of the gain comes from the adapter and not from the selection rule.

\begin{figure}[htbp]
\centering
\includegraphics[width=\linewidth]{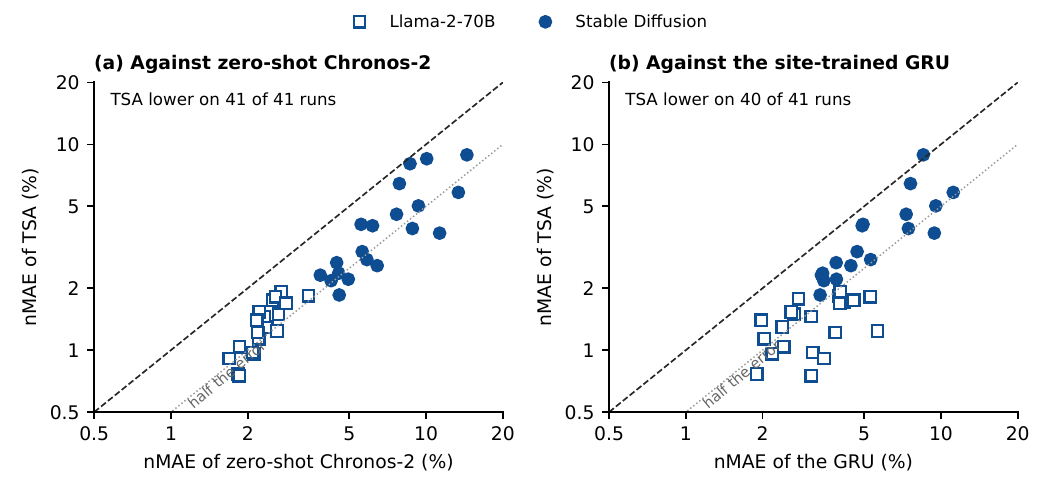}
\caption{nMAE of TSA on each test run against (a) zero-shot Chronos-2 and (b) the GRU. Below the dashed line TSA is better; the dotted line marks half the error.}
\label{fig:runs}
\end{figure}

Run by run, TSA beats zero-shot Chronos-2 on all 41 test runs, by 6.9 to 67.2\%, and the GRU on 40 of them (Fig.~\ref{fig:runs}).

The gain is similar on both workloads, 41.3\% (37.1 to 45.7\%) on the Llama runs and 42.2\% (33.5 to 49.6\%) on the Stable Diffusion runs. It is largest where the power changes level, because the adapter has learned the depth and length of the drops from past runs. On the 2,256 swing windows, whose range exceeds 10\% of their mean, TSA reaches 3.52\% against 6.10\% for Chronos-2 and 7.49\% for the GRU. The 665 flat windows give 0.55\% against 0.85\% for Chronos-2.

\begin{figure}[htbp]
\centering
\includegraphics[width=\linewidth]{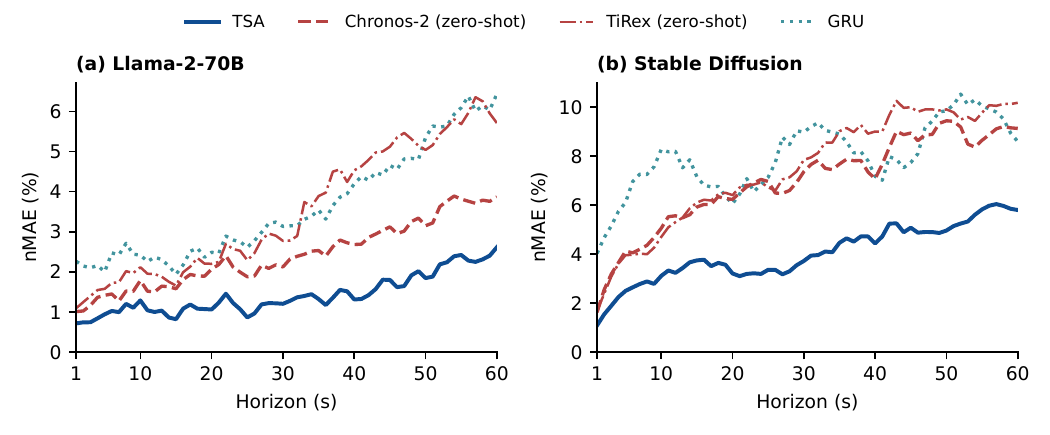}
\caption{nMAE over the 60~s horizon for (a) Llama-2-70B and (b) Stable Diffusion test runs.}
\label{fig:horizon}
\end{figure}

The error of TSA is below that of Chronos-2 at every second of the horizon, and the gap is largest at long lead times (Fig.~\ref{fig:horizon}). Over seconds 31 to 60 the nMAE of TSA is 1.79\% against 3.10\% on the Llama runs and 5.00\% against 8.45\% on the Stable Diffusion runs.

\begin{figure}[htbp]
\centering
\includegraphics[width=\linewidth]{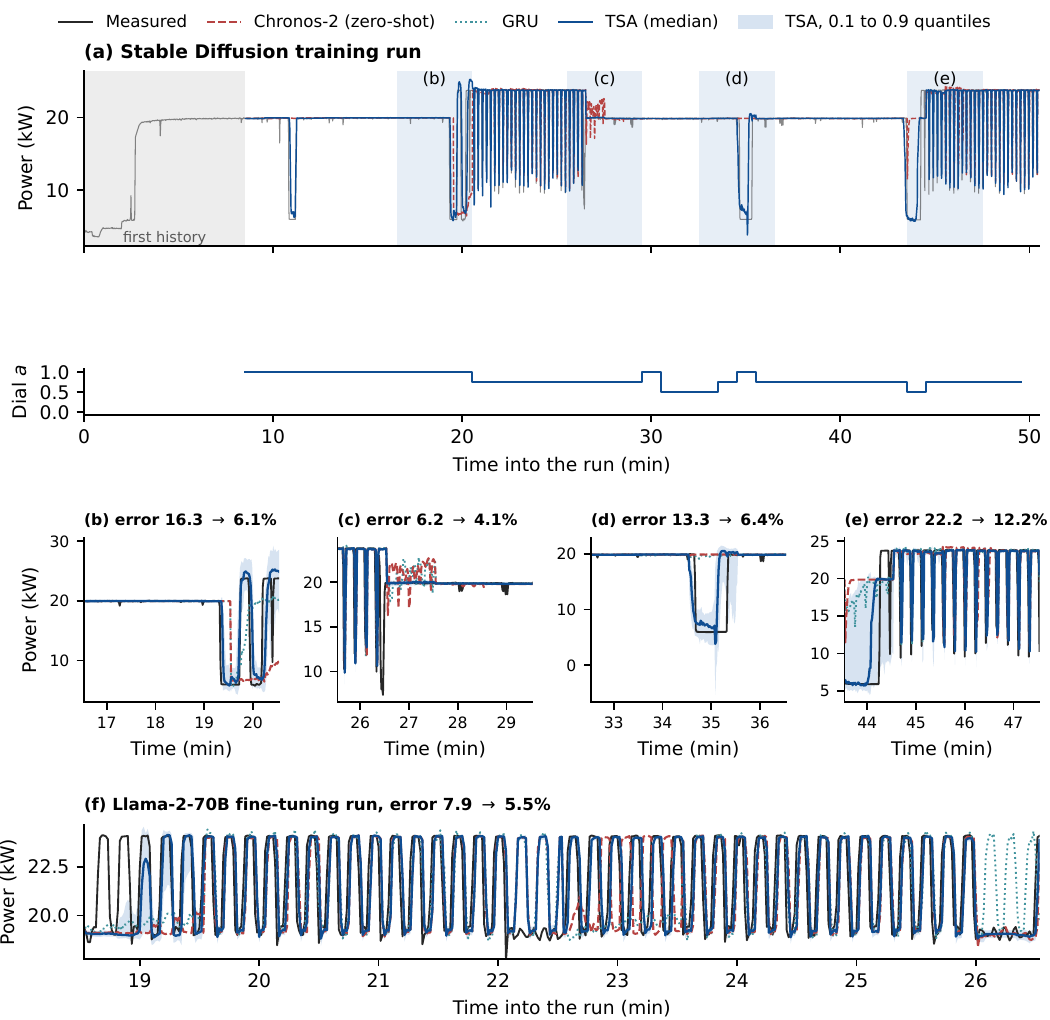}
\caption{Forecasts on one test run of each workload. (a) Stable Diffusion run with the dial. (b), (d), (e) Parts with the largest gain over zero-shot; (c) end of the oscillation. (f) Llama-2-70B run. Titles give the nMAE of zero-shot Chronos-2 and TSA.}
\label{fig:forecasts}
\end{figure}

Fig.~\ref{fig:forecasts} shows one test run of each workload. Panels (b), (d) and (e) are the parts of the Stable Diffusion run where TSA gains most, each with a sudden drop or change of pattern. In panel (d) the zero-shot median stays on the plateau through the drop, while TSA follows the power and reduces the error from 13.3 to 6.4\%. At the end of the oscillation (panel c) the zero-shot forecast keeps oscillating for a minute, whereas TSA follows the measured power. On the Llama run (panel f) the error falls from 7.9 to 5.5\%.

\subsection{Short record}\label{sec:runs}

To vary the record, the test folds were kept and the site was given $K=1$, 2, 4 or 8 runs of each workload from the other four folds, or all of them (16.4 on average), with three draws per size shared by all trained models. The full record here spans four folds against three in Table~\ref{tab:main}, and the adapter was selected on the last 20\% of each run (Section~\ref{sec:adapter}).

\begin{table}[htbp]
\centering
\caption{Error against past runs per workload in the record, NLR test runs. Changes against zero-shot Chronos-2 (95\% intervals); WQL of uncalibrated quantiles.}
\label{tab:record}
\scriptsize
\setlength{\tabcolsep}{3pt}
\resizebox{\linewidth}{!}{%
\begin{tabular}{lrrrrrr}
\toprule
 & \multicolumn{6}{c}{Past runs per workload} \\
\cmidrule(lr){2-7}
 & 0 & 1 & 2 & 4 & 8 & all (16.4) \\
\midrule
TSA, nMAE (\%) & 4.93 & 4.39 & 4.06 & 3.49 & 3.04 & 2.68 \\
TSA, WQL (\%) & 4.37 & 3.90 & 3.55 & 2.99 & 2.58 & 2.26 \\
Change of nMAE (\%) & & $-$10.8 & $-$17.6 & $-$29.1 & $-$38.3 & $-$45.6 \\
 & & ($-$17.7, $-$4.5) & ($-$21.6, $-$13.7) & ($-$33.3, $-$24.8) & ($-$42.0, $-$34.5) & ($-$48.8, $-$42.2) \\
Mean dial & 0 & 0.52 & 0.62 & 0.78 & 0.85 & 0.90 \\
\midrule
Best trained network, nMAE (\%) & & 9.85 & 7.71 & 6.01 & 5.28 & 5.76 \\
\bottomrule
\end{tabular}}
\end{table}

\begin{figure}[htbp]
\centering
\includegraphics[width=\linewidth]{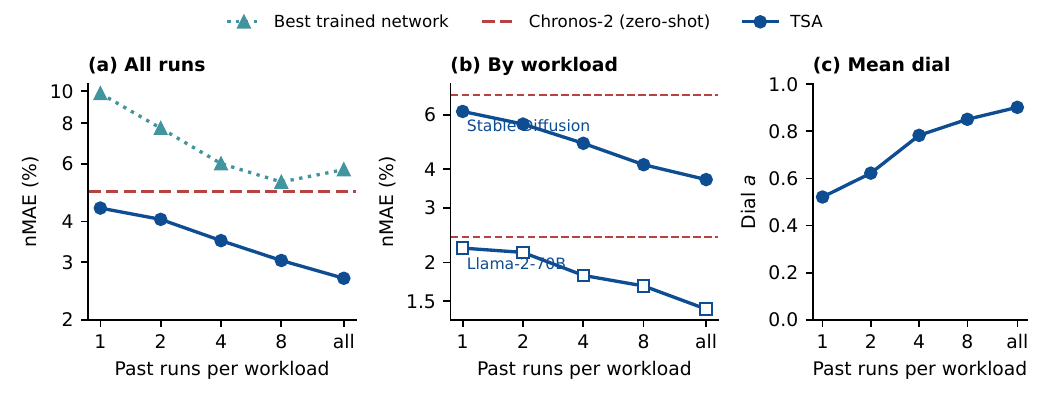}
\caption{Effect of past runs per workload. (a) nMAE of TSA, zero-shot Chronos-2 and the best trained network. (b) TSA by workload, zero-shot dashed. (c) Mean dial.}
\label{fig:record}
\end{figure}

With one run of each workload TSA reaches 4.39\%, which is 10.8\% (4.5 to 17.7\%) below zero-shot (Table~\ref{tab:record}, Fig.~\ref{fig:record}a). The reduction grows to 17.6, 29.1, 38.3 and 45.6\% with two, four, eight and all runs and has not levelled off. It grows on both workloads (Fig.~\ref{fig:record}b), from 11.6 to 46.8\% on Stable Diffusion and from 7.8 to 41.5\% on Llama. The mean dial rises from 0.52 to 0.90 (Fig.~\ref{fig:record}c).

The best trained network is worse than zero-shot Chronos-2 at every record size, and its error is 1.7 to 2.2 times that of TSA.

\subsection{Probabilistic quality}\label{sec:reserve}

A buffer or storage unit that acts on the forecast must cover the error in the worst seconds. Table~\ref{tab:reserve} gives, in percent of the mean power of the window, the error of the median exceeded in 5\% of forecast seconds (P95) and the mean width of the recalibrated 80\% interval.

\begin{table}[htbp]
\centering
\caption{Error exceeded in 5\% of seconds (P95) and 80\% interval width (Band), in \% of mean power.}
\label{tab:reserve}
\footnotesize
\setlength{\tabcolsep}{4pt}
\begin{tabular}{lrrrrrr}
\toprule
 & \multicolumn{2}{c}{All windows} & \multicolumn{2}{c}{Swing windows} & \multicolumn{2}{c}{Flat windows} \\
\cmidrule(lr){2-3}\cmidrule(lr){4-5}\cmidrule(lr){6-7}
Model & P95 & Band & P95 & Band & P95 & Band \\
\midrule
Chronos-2 (zero-shot) & 23.4 & 10.6 & 45.8 & 10.9 & 3.2 & 9.5 \\
TiRex (zero-shot) & 27.6 & 11.1 & 45.6 & 11.3 & 5.3 & 10.5 \\
GRU & 31.7 & 12.1 & 56.2 & 13.2 & 3.8 & 8.1 \\
LSTM & 33.4 & 12.4 & 52.4 & 13.6 & 3.7 & 8.2 \\
1D-CNN & 37.5 & 19.9 & 51.6 & 20.9 & 10.5 & 16.6 \\
DLinear & 47.5 & 25.6 & 58.6 & 25.6 & 18.0 & 25.9 \\
PatchTST & 36.6 & 15.4 & 46.7 & 16.6 & 10.9 & 11.4 \\
\midrule
TSA (proposed) & \textbf{10.7} & \textbf{6.7} & \textbf{15.1} & \textbf{7.6} & \textbf{1.8} & 3.5 \\
\bottomrule
\end{tabular}
\end{table}

\begin{figure}[htbp]
\centering
\includegraphics[width=\linewidth]{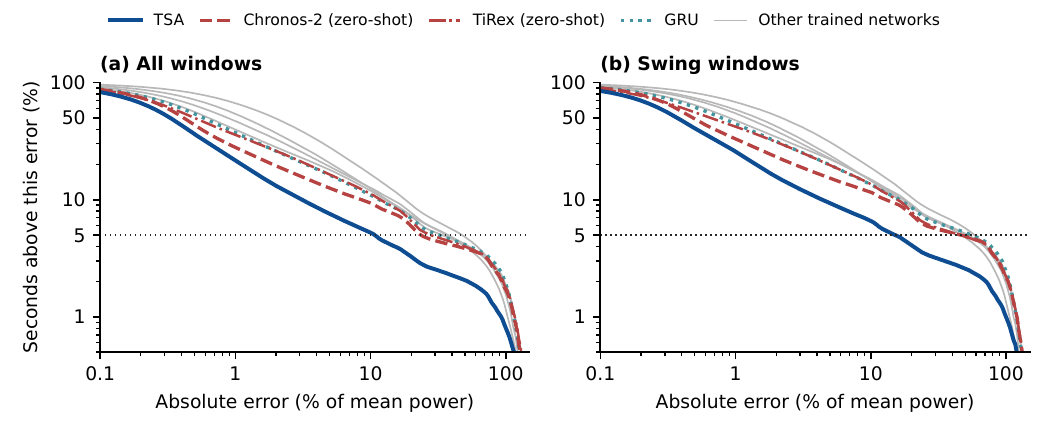}
\caption{Exceedance of the absolute error on (a) all and (b) swing test windows. Dotted lines mark 5\%.}
\label{fig:exceedance}
\end{figure}

With TSA, P95 is 10.7\% of mean power, against 23.4\% for Chronos-2, 27.6\% for TiRex and 31.7\% for the GRU, and the 80\% interval narrows from 10.6 to 6.7\%. TSA has the lowest curve at every error level from 0.4 to about 100\% of mean power (Fig.~\ref{fig:exceedance}). The error exceeded in 1\% of seconds is also lowest for TSA, at 92.3\% against 103.3 to 117.1\%. Most of the gain is in the swing windows, where P95 is 15.1\% against 45.8\% for Chronos-2. In the flat windows it falls from 3.2 to 1.8\%.

\subsection{Ablation and sensitivity}\label{sec:ablation}

Table~\ref{tab:ablation} adds the parts of the tracker one at a time on the validation runs. With $a=1$ throughout, the fine-tuned model is 17.0\% worse than zero-shot with one past run per workload and 90\% worse on Stable Diffusion runs forecast from a Llama record. Switching between zero-shot and the full adapter removes most of this loss. Five dial settings lower the error by a further 4.8\% (1.5 to 8.0\%) with one past run, and replay helps with the full record. TSA has a lower error than the two-setting tracker in all four columns, significantly in three.

\begin{table}[htbp]
\centering
\caption{Tracker ablation, nMAE (\%) on NLR validation runs. Last rows: TSA against the two-setting tracker (95\% interval).}
\label{tab:ablation}
\scriptsize
\setlength{\tabcolsep}{2pt}
\begin{tabular}{lrrrr}
\toprule
 & One past run & Full & \multicolumn{2}{c}{Workload not in the record} \\
\cmidrule(lr){4-5}
Forecast issued & per workload & record & Stable Diffusion & Llama \\
\midrule
Zero-shot ($a=0$) & 4.79 & 4.79 & 6.76 & 2.33 \\
Full adapter ($a=1$) & 5.60 & 3.00 & 12.86 & 3.10 \\
Tracker, two settings ($a\in\{0,1\}$), no replay & 4.51 & 3.05 & 6.95 & 2.46 \\
Tracker, five settings, no replay & 4.30 & 3.03 & 6.92 & 2.34 \\
Tracker, five settings and replay (TSA) & 4.32 & 2.96 & 6.89 & 2.36 \\
\midrule
TSA against two settings (\%) & $-$4.2 & $-$2.8 & $-$0.8 & $-$4.0 \\
 & ($-$7.8, $-$0.4) & ($-$4.9, $-$0.6) & ($-$3.1, $+$1.3) & ($-$7.1, $-$1.4) \\
\bottomrule
\end{tabular}
\end{table}

With one past run, two and three settings (both with replay) are 7.4\% (3.4 to 11.3\%) and 4.3\% (2.2 to 6.8\%) worse than five, and nine settings gain less than 1\%. With the full record all four grids are within 1.1\% of each other.

Tracker memories of 30 to 240~s are 3.1 to 4.3\% worse than 512~s with one past run (significantly for 120 and 240~s), while 1,024~s or the whole job change the error by at most 1.0\%. Selecting one setting is also better than averaging. With the full record, inverse-loss weighted averages of the zero-shot and $a=1$ forecasts are 3.7 to 14.3\% worse, and an equal average is 25.2\% (18.8 to 33.3\%) worse.

The start of a job is the hardest part to forecast. With the full record, zero-shot forecasts made 182 to 302~s into a validation run have an nMAE of 20.9\%, against 8.8\% at $a=1$. For forecasts made at 332 to 482~s these fall to 3.3 and 1.3\%.

Table~\ref{tab:rank} varies the rank $r$. The nMAE falls from 3.25\% at rank 8 to 2.99\% at rank 32, and rank 64 gives no further gain ($-0.3$\%, $-2.9$ to $+2.0$\%).

\begin{table}[htbp]
\centering
\caption{Adapter rank, NLR validation runs, full record, $a=1$. Change against zero-shot Chronos-2 (95\% interval).}
\label{tab:rank}
\footnotesize
\setlength{\tabcolsep}{4pt}
\begin{tabular}{rrrrl}
\toprule
Rank & Trained weights & nMAE (\%) & WQL (\%) & Change (\%) \\
\midrule
8 & 1.21 M & 3.25 & 2.70 & $-$32.1 ($-$39.8, $-$23.3) \\
16 & 2.41 M & 3.10 & 2.61 & $-$35.2 ($-$43.1, $-$26.1) \\
32 (used in TSA) & 4.83 M & 2.99 & 2.53 & $-$37.6 ($-$45.6, $-$28.5) \\
64 & 9.66 M & 2.98 & 2.56 & $-$37.8 ($-$46.9, $-$27.5) \\
\bottomrule
\end{tabular}
\end{table}

\subsection{Unseen workload}\label{sec:unseen}

To test an unseen workload, the adapter was trained on the runs of one workload and applied to the test runs of the other (Table~\ref{tab:unseen}). At $a=1$ it is 68.2\% (51.1 to 82.5\%) worse than zero-shot on the Stable Diffusion runs and 32.2\% (19.9 to 44.6\%) worse on the Llama runs.

\begin{table}[htbp]
\centering
\caption{Workload absent from the record, NLR test runs. Change: TSA against the fine-tuned model (95\% interval).}
\label{tab:unseen}
\scriptsize
\setlength{\tabcolsep}{2pt}
\begin{tabular}{llrrlr}
\toprule
Test runs & Forecast issued & nMAE (\%) & WQL (\%) & Change (\%) & Mean dial \\
\midrule
Stable Diffusion & Fine-tuned ($a=1$) & 11.70 & 10.09 & & 1 \\
(Llama record) & TSA & 7.18 & 6.29 & $-$38.6 ($-$43.4, $-$33.1) & 0.30 \\
 & Zero-shot ($a=0$) & 6.95 & 6.16 & & 0 \\
\midrule
Llama & Fine-tuned ($a=1$) & 3.19 & 2.82 & & 1 \\
(Stable Diffusion record) & TSA & 2.46 & 2.18 & $-$23.0 ($-$29.2, $-$16.3) & 0.36 \\
 & Zero-shot ($a=0$) & 2.41 & 2.15 & & 0 \\
\bottomrule
\end{tabular}
\end{table}

\begin{figure}[htbp]
\centering
\includegraphics[width=\linewidth]{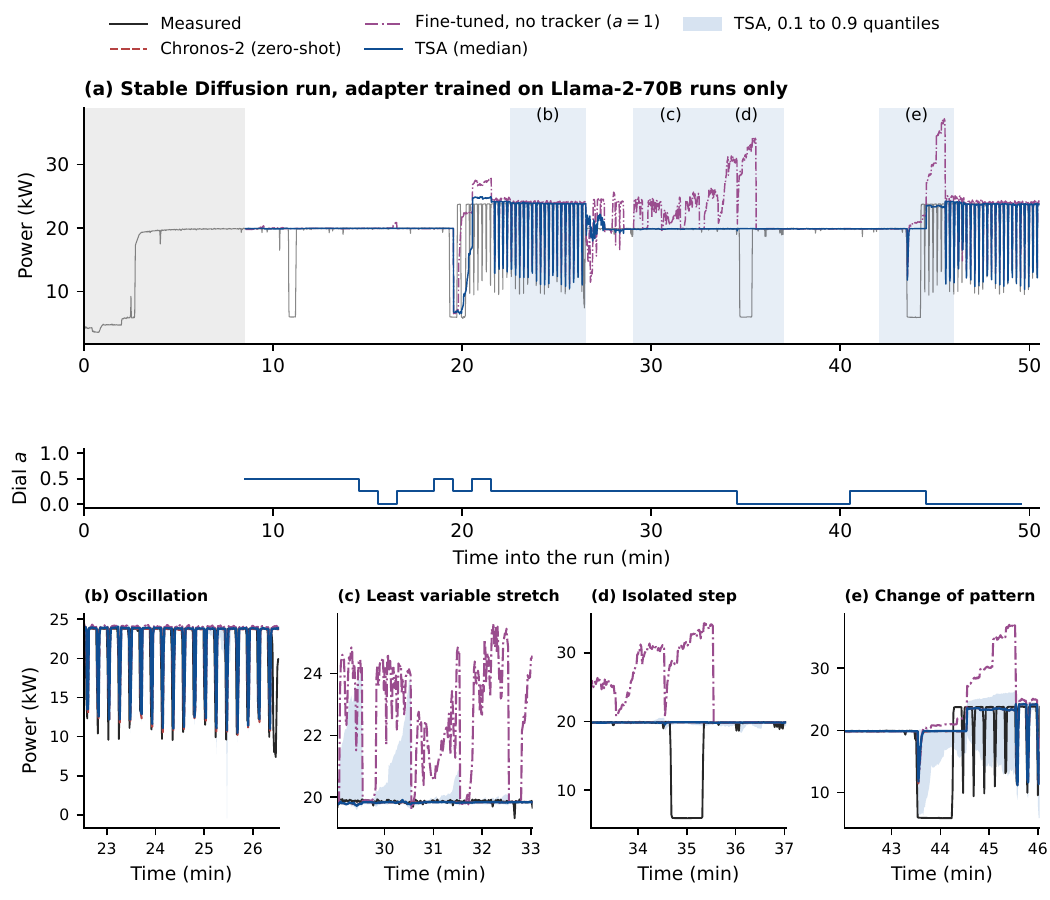}
\caption{The Stable Diffusion run of Fig.~\ref{fig:forecasts} with an adapter trained on Llama-2-70B runs only. (a) Whole run with the dial. (b) to (e) Parts chosen from the measured power.}
\label{fig:unseen}
\end{figure}

On the Stable Diffusion run of Fig.~\ref{fig:forecasts} (Fig.~\ref{fig:unseen}), the median at $a=1$ leaves the measured power for minutes and exceeds 35~kW on a 20~kW plateau. The tracker lowers the dial to a mean of 0.22, and the issued forecast stays close to zero-shot.

Over all test runs, the error of TSA is 38.6\% (33.1 to 43.4\%) below that of the fine-tuned model on Stable Diffusion and 23.0\% (16.3 to 29.2\%) below it on Llama. It stays within 3.2\% ($-0.6$ to $+6.4$\%) and 1.8\% ($-0.6$ to $+3.9$\%) of zero-shot. The mean dials are 0.30 and 0.36, against 0.89 for workloads in the record.

\begin{figure}[htbp]
\centering
\includegraphics[width=\linewidth]{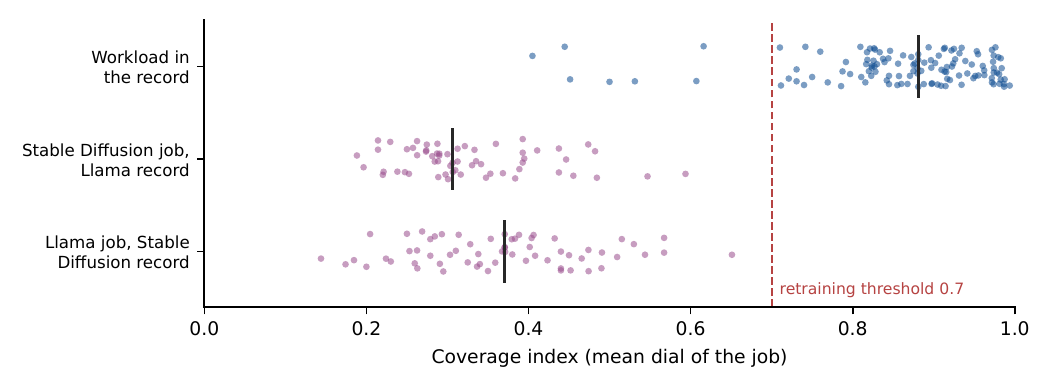}
\caption{Coverage index per NLR test job and seed. Bars: medians; dashed line: $\theta=0.7$.}
\label{fig:index}
\end{figure}

The coverage index separates the two cases (Fig.~\ref{fig:index}). Covered jobs have a median of 0.88, with 90\% above 0.74. Uncovered jobs have medians of 0.31 (Stable Diffusion) and 0.37 (Llama), and none exceeds 0.65. A threshold of 0.7 flags all uncovered jobs and 5.7\% of the covered ones.

\subsection{Power reserve for storage and generation}\label{sec:battery}

A site that supplies a training job has to act on two time scales. Fast storage follows the load second by second, and on-site generation is scheduled for the next block of time. Both need a reserve above and below the scheduled power to cover the forecast error. One 60~s forecast serves both. Every 30~s the median schedules each of the next 30~s for storage, and the mean of the median over seconds 31 to 60 schedules generation.

The reserve held above and below the schedule is
\begin{equation}
R^{+} = c\,\big(q_{0.9}-q_{0.5}+\delta\big), \qquad R^{-} = c\,\big(q_{0.5}-q_{0.1}+\delta\big),
\label{eq:battery}
\end{equation}
where $q_{0.1}$, $q_{0.5}$ and $q_{0.9}$ are the forecast quantiles and $\delta$ is a small floor. The factor $c$ is set so that the reserve covers 95\% of the errors on the validation runs. A constant reserve and one proportional to the range of the last 512~s were also allowed. The form of the reserve, $\delta$ (0.5 or 2\% of mean power) and $c$ were chosen for every model and split on validation runs outside the test fold, also where the adapter had only one past run. The simple rules predict the mean of the last 1 to 512~s or repeat the last cycle of the load, and the best of them was chosen in the same way. The GRU was trained on the same records as the adapter.

\begin{table}[htbp]
\centering
\caption{Reserve held for 95\% coverage (\% of mean power, 41 NLR test runs), and change with TSA (95\% interval). Lowest in bold.}
\label{tab:battery}
\scriptsize
\setlength{\tabcolsep}{2pt}
\resizebox{\linewidth}{!}{%
\begin{tabular}{lrrrrrr}
\toprule
 & \multicolumn{3}{c}{Each second, 1 to 30 s ahead} & \multicolumn{3}{c}{30 s mean, 31 to 60 s ahead} \\
\cmidrule(lr){2-4}\cmidrule(lr){5-7}
Site record & One past run & Full & Unseen workload & One past run & Full & Unseen workload \\
\midrule
Best simple rule & 52.9 & 52.9 & 52.9 & 34.0 & 34.0 & \textbf{34.0} \\
GRU & 46.3 & 11.0 & 67.7 & 36.6 & 31.9 & 37.3 \\
Fine-tuned ($a=1$) & 13.8 & \textbf{4.5} & 21.6 & \textbf{22.1} & \textbf{6.2} & 48.4 \\
Chronos-2 (zero-shot) & 10.4 & 10.4 & 10.4 & 37.9 & 37.9 & 37.9 \\
\midrule
TSA (proposed) & \textbf{8.0} & \textbf{4.5} & \textbf{9.9} & 22.9 & \textbf{6.2} & 37.8 \\
\midrule
\multicolumn{7}{l}{Change when the model is replaced by TSA (\%)} \\
Best simple rule & $-$84.8 & $-$91.5 & $-$81.3 & $-$32.5 & $-$81.8 & $+$11.1 \\
 & ($-$86.6, $-$82.4) & ($-$92.4, $-$90.3) & ($-$82.6, $-$79.6) & ($-$39.7, $-$22.7) & ($-$84.6, $-$78.1) & ($+$10.3, $+$12.1) \\
GRU & $-$82.6 & $-$59.0 & $-$85.4 & $-$37.4 & $-$80.6 & $+$1.2 \\
 & ($-$88.2, $-$71.4) & ($-$62.6, $-$55.3) & ($-$86.4, $-$84.0) & ($-$51.8, $-$14.3) & ($-$83.6, $-$76.7) & ($-$0.2, $+$2.6) \\
Fine-tuned ($a=1$) & $-$41.7 & $+$0.6 & $-$54.1 & $+$3.7 & $-$0.7 & $-$21.9 \\
 & ($-$45.9, $-$36.7) & ($-$2.2, $+$3.4) & ($-$56.4, $-$50.9) & ($-$4.9, $+$14.3) & ($-$2.9, $+$1.7) & ($-$28.2, $-$14.9) \\
Chronos-2 (zero-shot) & $-$22.7 & $-$56.8 & $-$4.9 & $-$39.5 & $-$83.7 & $-$0.3 \\
 & ($-$27.6, $-$17.4) & ($-$59.9, $-$53.2) & ($-$7.8, $-$1.8) & ($-$45.8, $-$31.0) & ($-$86.1, $-$80.4) & ($-$0.7, $+$0.0) \\
\bottomrule
\end{tabular}}
\end{table}

\begin{figure}[htbp]
\centering
\includegraphics[width=\linewidth]{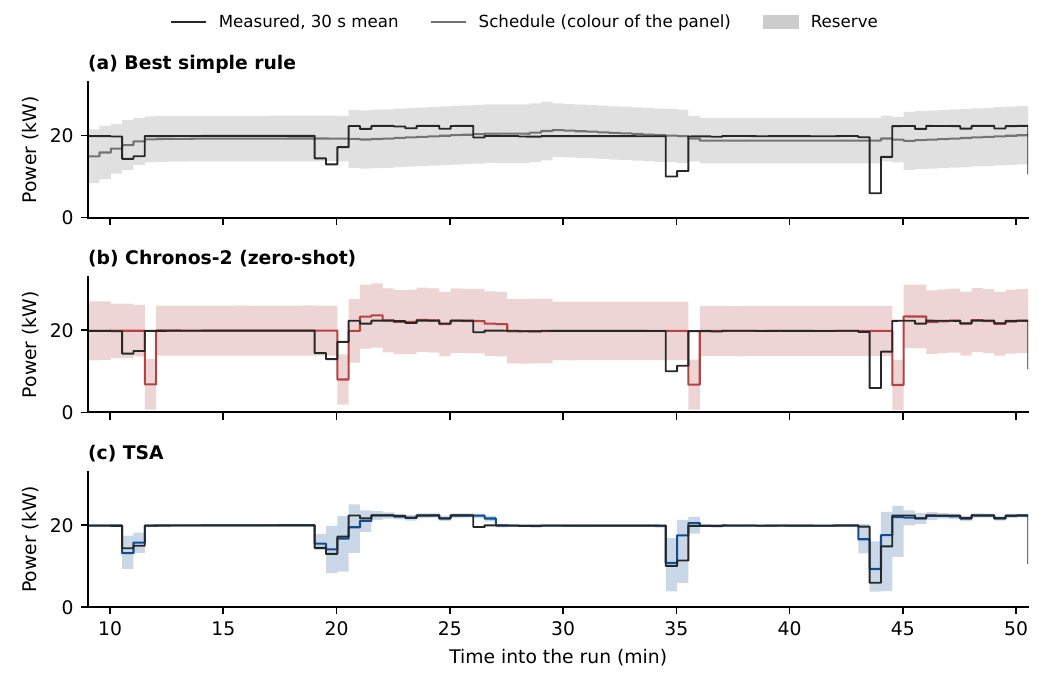}
\caption{Generation schedule and reserve 31 to 60~s ahead for the Stable Diffusion run of Fig.~\ref{fig:forecasts}, full record: (a) best simple rule, (b) zero-shot Chronos-2, (c) TSA.}
\label{fig:battery}
\end{figure}

With a full record TSA holds 4.5\% of mean power for the next 30~s, against 10.4\% for zero-shot Chronos-2 and 11.0\% for the GRU (Table~\ref{tab:battery}). For generation scheduled 30~s ahead it holds 6.2\%, while the GRU, the best simple rule and zero-shot Chronos-2 need 31.9 to 37.9\% (Fig.~\ref{fig:battery}). For one synchronous cluster of 100~MW this is 6.2~MW against at least 31.9~MW. With a full record the power left uncovered is also lowest for TSA at both time scales. The coverage of all models is between 93.5 and 95.6\%.

One past run per workload already lowers the reserve of zero-shot Chronos-2 by 22.7\% for the next 30~s and by 39.5\% for generation. On an unseen workload TSA holds about the same reserve as zero-shot, and 54.1 and 21.9\% less than the fine-tuned model.

The forecast lowers the reserve that is held, not the power rating of the storage, which is set by the drops of the load. To test the storage, generation was scheduled 30~s ahead with a ramp limit of 0.5\% of mean power per second, between the rates of gas turbines and gas engines \citep{ghosh2026phased}, and storage with 95\% efficiency each way supplied the difference. With a full record the peak storage power averages 95 to 96\% of mean power for every model in Table~\ref{tab:battery}. A lithium-ion battery limited to 4C would therefore need about 24~MWh for a cluster of 100~MW, whatever the forecast. The energy that moves through the storage is only 1.1~MWh, which suits supercapacitors or flywheels. For such storage, TSA with a full record needs 13.2\% (6.7 to 20.6\%) less energy capacity than the best simple rule.

\subsection{Computational cost and retraining}\label{sec:cost}

A zero-shot forecast of Chronos-2 takes 5.9~ms on the GPU (Table~\ref{tab:cost}), and the five settings of TSA take 10.8~ms in one pass, against 8.7~ms for one setting. On the CPU (AMD Ryzen 9 9950X, 8 threads) the zero-shot forecast takes 26.8~ms and TSA 82.2~ms, so a forecast can be issued every second without a GPU.

\begin{table}[htbp]
\centering
\caption{Model size and time per 512~s window on one NVIDIA RTX 5090 (TiRex uncompiled).}
\label{tab:cost}
\footnotesize
\setlength{\tabcolsep}{4pt}
\begin{tabular}{lrrr}
\toprule
 & Model & Trained & Time per \\
Model & weights & weights & forecast (ms) \\
\midrule
Chronos-2 (zero-shot) & 119.5 M & none & 5.9 \\
TiRex (zero-shot) & 35.3 M & none & 181 \\
TSA, five dial settings in one pass & 119.5 M & 4.83 M & 10.8 \\
\bottomrule
\end{tabular}
\end{table}

\begin{figure}[htbp]
\centering
\includegraphics[width=\linewidth]{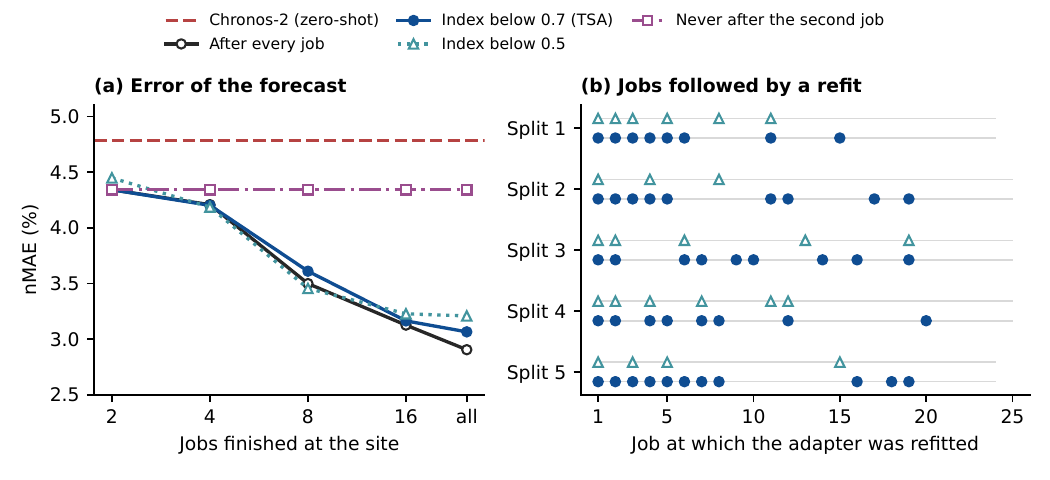}
\caption{Retraining on the coverage index, NLR validation runs. (a) nMAE against jobs finished. (b) Refits per split for $\theta=0.7$ (filled) and $\theta=0.5$ (open).}
\label{fig:retraining}
\end{figure}

Fitting the adapter on 31.0~h of power takes 121~s on one GPU. A fit has at most 4,000 steps, so this time hardly grows with the record. Refitting only after jobs with a coverage index below 0.7 uses 9.0 fits over the first 25 jobs, the last of them between the 15th and the 20th job (Fig.~\ref{fig:retraining}). The final nMAE of 3.07\% is within 5.5\% ($-1.4$ to $+13.7$\%) of the 2.91\% reached by refitting after every job, with 63\% fewer fits. Without refits after the second job the error stays at 4.34\%, 49.4\% (35.8 to 66.8\%) above that reference.

A threshold of 0.5 uses 4.8 fits but raises the nMAE with the whole record to 3.21\%, 10.4\% (0.4 to 22.3\%) above the reference.

\section{Case study II: a second system}\label{sec:second}

The second system tests TSA on another machine and workload with no setting changed. The data are five MLPerf Training power logs from Lenovo \citep{mattson2020mlperf,tschand2024mlperf}: RetinaNet training on one node, sampled at 1~s and 22~min long (Table~\ref{tab:data}). The node draws about 10~kW and drops below 4~kW for 24 to 30~s four times per run. TSA is compared with its zero-shot starting point.

Each run was forecast with a record of 1, 2 or 4 of the other runs (three draws for 1 and 2 runs), every 30~s from 512~s on, which gives 26 windows per run. With no runs left for recalibration, the quantiles are scored as issued and the intervals resample windows.

\begin{table}[htbp]
\centering
\caption{TSA on the second system (5 runs, 130 windows) against runs in the record; uncalibrated quantiles.}
\label{tab:site}
\footnotesize
\setlength{\tabcolsep}{4pt}
\begin{tabular}{lrrrr}
\toprule
 & \multicolumn{4}{c}{Runs in the site record} \\
\cmidrule(lr){2-5}
 & 0 & 1 & 2 & 4 \\
\midrule
nMAE (\%) & 4.90 & 1.60 & 1.37 & 1.25 \\
WQL (\%) & 3.70 & 1.36 & 1.16 & 1.06 \\
Change of nMAE (\%) & & $-$67.4 & $-$72.0 & $-$74.4 \\
 & & ($-$72.3, $-$59.3) & ($-$76.6, $-$64.6) & ($-$79.5, $-$66.1) \\
Mean dial & 0 & 0.77 & 0.79 & 0.87 \\
\bottomrule
\end{tabular}
\end{table}

Zero-shot Chronos-2 reaches 4.90\% on these runs (Table~\ref{tab:site}). With one run in the record TSA reaches 1.60\%, 67.4\% (59.3 to 72.3\%) lower, and 1.25\% with four, while the WQL falls from 3.70\% to between 1.06 and 1.36\%. The drops of this node repeat with the same depth and length, so the adapter learns them from a single run. The mean dial is 0.77 with one run and 0.87 with four.

\section{Scope and limitations}\label{sec:limits}

The results hold for single synchronous jobs. In a campus total, the swings of unsynchronised jobs partly cancel, and the quantiles of single jobs cannot be added, so TSA would have to be tested on the aggregate. The NLR record holds two workloads, and one rank-32 adapter lowered the error by 41 to 42\% on each. Whether it can serve dozens of workloads is open. The tracker limits the risk, since it kept an unseen workload within 3.2\% of zero-shot, and a bank of adapters could be selected by the same loss. As the record grows, training windows could be drawn equally from every workload or from recent runs only, which was not tested.

\section{Conclusion}\label{sec:conclusion}

This paper proposed TSA, to the best of the author's knowledge the first use of a time-series foundation model for the power of AI training jobs. It forecasts this power 60~s ahead from the first day of a site and improves as runs are logged. The main findings on 41 measured training runs and a second system are as follows.
\begin{itemize}
  \item Zero-shot Chronos-2 beat five networks trained on about 25 site runs (nMAE 4.93\% against 6.03\% for the best).
  \item TSA lowered the nMAE of zero-shot Chronos-2 by 42.0\% and of the best site-trained network by 52.6\%, was better than zero-shot on every test run, and reduced the error exceeded in 5\% of seconds from 23.4\% to 10.7\% of mean power.
  \item The gain grew with the record, from 10.8\% with one past run per workload to 45.6\% with 16, without levelling off. On the second system one past run gave 67.4\%.
  \item On a workload absent from the record, plain fine-tuning was 68.2\% worse than zero-shot, whereas TSA stayed within 3.2\% of zero-shot.
  \item At 95\% coverage and with a full record, TSA held a reserve of 4.5\% of mean power for the next 30~s, against 10.4\% for zero-shot, and 6.2\% for generation scheduled 30~s ahead, against 34.0\% for the best rule without a forecast. On an unseen workload its reserve was about that of zero-shot.
  \item The mean dial of a finished job identified the jobs that the record did not cover. Retraining only when it was low used 63\% fewer fits than retraining after every job, with an error within 5.5\%.
\end{itemize}
Future work will test TSA on the total load of a campus and on sites with more workloads.

\section*{CRediT authorship contribution statement}
\textbf{Muhammad Haseeb Arshad:} Conceptualization, Methodology, Software, Validation, Formal analysis, Investigation, Data curation, Visualization, Writing -- original draft, Writing -- review \& editing.

\section*{Declaration of competing interest}
The author declares no known competing financial interests or personal relationships that could have appeared to influence the work reported in this paper.

\section*{Funding}
This research did not receive any specific grant from funding agencies in the public, commercial, or not-for-profit sectors.

\section*{Data availability}
The power measurements used in this study are public. The NLR dataset \citep{vercellino2026dataset} is available at \url{https://doi.org/10.7799/3025227}, and the power logs of the second system are part of the MLPerf Training results \citep{tschand2024mlperf}. The code is available from the corresponding author on request.

\bibliographystyle{elsarticle-num-names}
\bibliography{refs}

\begin{thebibliography}{41}
\expandafter\ifx\csname natexlab\endcsname\relax\def\natexlab#1{#1}\fi
\providecommand{\url}[1]{\texttt{#1}}
\providecommand{\href}[2]{#2}
\providecommand{\path}[1]{#1}
\providecommand{\DOIprefix}{doi:}
\providecommand{\ArXivprefix}{arXiv:}
\providecommand{\URLprefix}{URL: }
\providecommand{\Pubmedprefix}{pmid:}
\providecommand{\doi}[1]{\href{http://dx.doi.org/#1}{\path{#1}}}
\providecommand{\Pubmed}[1]{\href{pmid:#1}{\path{#1}}}
\providecommand{\bibinfo}[2]{#2}
\ifx\xfnm\relax \def\xfnm[#1]{\unskip,\space#1}\fi
\bibitem[{Choukse et~al.(2025)Choukse, Warrier, Heath, Belmont, Zhao, Khan,
  Harry, Kappel, Hewett, Datta et~al.}]{choukse2025power}
\bibinfo{author}{E.~Choukse}, \bibinfo{author}{B.~Warrier},
  \bibinfo{author}{S.~Heath}, \bibinfo{author}{L.~Belmont},
  \bibinfo{author}{A.~Zhao}, \bibinfo{author}{H.~A. Khan},
  \bibinfo{author}{B.~Harry}, \bibinfo{author}{M.~Kappel},
  \bibinfo{author}{R.~J. Hewett}, \bibinfo{author}{K.~Datta}, et~al.,
  \bibinfo{title}{Power stabilization for {AI} training datacenters},
  \bibinfo{year}{2025}. \DOIprefix\doi{10.48550/arXiv.2508.14318}.
  \href{http://arxiv.org/abs/2508.14318}{{\tt arXiv:2508.14318}}.
\bibitem[{Vercellino et~al.(2026)Vercellino, Willard, Campos, da~Silva~Pereira,
  Hull, Selensky, and Mueller}]{vercellino2026measurement}
\bibinfo{author}{R.~Vercellino}, \bibinfo{author}{J.~Willard},
  \bibinfo{author}{G.~Campos}, \bibinfo{author}{W.~da~Silva~Pereira},
  \bibinfo{author}{O.~Hull}, \bibinfo{author}{M.~Selensky},
  \bibinfo{author}{J.~Mueller},
\newblock \bibinfo{title}{Measurement of generative {AI} workload power
  profiles for whole-facility data center infrastructure planning},
\newblock \bibinfo{journal}{Advances in Applied Energy} \bibinfo{volume}{24}
  (\bibinfo{year}{2026}) \bibinfo{pages}{100320}.
  \DOIprefix\doi{10.1016/j.adapen.2026.100320}.
\bibitem[{{North American Electric Reliability Corporation, Large Loads Task
  Force}(2025)}]{nerc2025largeloads}
\bibinfo{author}{{North American Electric Reliability Corporation, Large Loads
  Task Force}}, \bibinfo{title}{Characteristics and Risks of Emerging Large
  Loads}, \bibinfo{type}{White Paper}, NERC, \bibinfo{year}{2025}.
\bibitem[{Arshad et~al.(2026)Arshad, Abido, and Zhao}]{arshad2026impact}
\bibinfo{author}{M.~H. Arshad}, \bibinfo{author}{M.~A. Abido},
  \bibinfo{author}{Q.~Zhao}, \bibinfo{title}{Impact of measurement-calibrated
  periodic large language model training loads on system frequency and
  inter-area oscillations}, \bibinfo{year}{2026}.
  \DOIprefix\doi{10.48550/arXiv.2612.23294}, \bibinfo{note}{arXiv:2612.23294
  [preprint]}.
\bibitem[{Gu et~al.(2026)Gu, Nabih, Kudva, Mosa, Abramson, Elasser, and
  Gray}]{gu2026active}
\bibinfo{author}{L.~Gu}, \bibinfo{author}{A.~Nabih},
  \bibinfo{author}{S.~Kudva}, \bibinfo{author}{M.~Mosa},
  \bibinfo{author}{R.~Abramson}, \bibinfo{author}{Y.~Elasser},
  \bibinfo{author}{C.~T. Gray},
\newblock \bibinfo{title}{Active power buffer for smoothing {GPU} workload
  transients in data center power delivery},
\newblock in: \bibinfo{booktitle}{2026 IEEE Applied Power Electronics
  Conference and Exposition (APEC)}, \bibinfo{year}{2026}, pp.
  \bibinfo{pages}{158--163}. \DOIprefix\doi{10.1109/apec51134.2026.11516732}.
\bibitem[{Ross et~al.(2026)Ross, Lyu, Nwaneto, Mohiuddin, and
  Nassif}]{ross2026gridforming}
\bibinfo{author}{B.~A. Ross}, \bibinfo{author}{X.~Lyu}, \bibinfo{author}{U.~C.
  Nwaneto}, \bibinfo{author}{S.~M. Mohiuddin}, \bibinfo{author}{A.~B. Nassif},
\newblock \bibinfo{title}{Using grid-forming energy storage systems to provide
  dynamic active power support for hyperscale data center},
\newblock \bibinfo{journal}{IEEE Access} \bibinfo{volume}{14}
  (\bibinfo{year}{2026}) \bibinfo{pages}{29250--29259}.
  \DOIprefix\doi{10.1109/access.2026.3666746}.
\bibitem[{Ren et~al.(2026)Ren, Sun, Wang, and Harrison}]{ren2026grid}
\bibinfo{author}{P.~Ren}, \bibinfo{author}{W.~Sun}, \bibinfo{author}{Y.~Wang},
  \bibinfo{author}{G.~Harrison},
\newblock \bibinfo{title}{Grid frequency stability support potential of data
  center: A quantitative assessment of flexibility},
\newblock \bibinfo{journal}{IEEE Transactions on Industry Applications}
  \bibinfo{volume}{62} (\bibinfo{year}{2026}) \bibinfo{pages}{8366--8375}.
  \DOIprefix\doi{10.1109/tia.2026.3654496}.
\bibitem[{Haggi and Morankar(2026)}]{haggi2026resilient}
\bibinfo{author}{H.~Haggi}, \bibinfo{author}{C.~Morankar},
  \bibinfo{title}{Resilient design and optimal operation of battery energy
  storage systems for behind-the-meter data center microgrids},
  \bibinfo{year}{2026}. \DOIprefix\doi{10.48550/arXiv.2609.19342},
  \bibinfo{note}{arXiv:2609.19342 [preprint]}.
\bibitem[{Ghosh et~al.(2026)Ghosh, Mohammed, and Sadi}]{ghosh2026phased}
\bibinfo{author}{S.~Ghosh}, \bibinfo{author}{N.~Mohammed},
  \bibinfo{author}{M.~A.~H. Sadi}, \bibinfo{title}{A phased development
  framework enabling islanded operation of sustainable {AI} data centers with
  onsite grid-following and grid-forming energy architectures},
  \bibinfo{year}{2026}. \DOIprefix\doi{10.48550/arXiv.2607.17391},
  \bibinfo{note}{arXiv:2607.17391 [preprint]}.
\bibitem[{Mughees et~al.(2025)Mughees, Li, Chen, and Li}]{mughees2025short}
\bibinfo{author}{M.~Mughees}, \bibinfo{author}{Y.~Li},
  \bibinfo{author}{Y.~Chen}, \bibinfo{author}{Y.~R. Li},
\newblock \bibinfo{title}{Short-term load forecasting for {AI}-data center},
\newblock in: \bibinfo{booktitle}{2025 IEEE Power \& Energy Society General
  Meeting (PESGM)}, \bibinfo{year}{2025}, pp. \bibinfo{pages}{1--5}.
  \DOIprefix\doi{10.1109/pesgm52009.2025.11225317}.
\bibitem[{Saleh et~al.(2026)Saleh, Chawla, Bayhan, Abu-Rub, and
  Ghrayeb}]{saleh2026physics}
\bibinfo{author}{M.~A. Saleh}, \bibinfo{author}{S.~Chawla},
  \bibinfo{author}{S.~Bayhan}, \bibinfo{author}{H.~Abu-Rub},
  \bibinfo{author}{A.~Ghrayeb},
\newblock \bibinfo{title}{A physics-aware framework for short-term {GPU} power
  forecasting of {AI} data centers},
\newblock in: \bibinfo{booktitle}{Proceedings of the 32nd ACM SIGKDD Conference
  on Knowledge Discovery and Data Mining V.2}, \bibinfo{year}{2026}, pp.
  \bibinfo{pages}{4115--4126}. \DOIprefix\doi{10.1145/3770855.3818033}.
\bibitem[{Wang et~al.(2026)Wang, Chen, Zhang, Sui, and
  Shi}]{wang2026deployment}
\bibinfo{author}{L.~Wang}, \bibinfo{author}{J.~Chen},
  \bibinfo{author}{Y.~Zhang}, \bibinfo{author}{F.~Sui},
  \bibinfo{author}{D.~Shi},
\newblock \bibinfo{title}{Deployment-efficient short-term load forecasting in
  {AI} data centers via sequence-to-point knowledge distillation},
\newblock in: \bibinfo{booktitle}{2026 IEEE International Conference on
  Communications, Control, and Computing Technologies for Smart Grids
  (SmartGridComm)}, \bibinfo{year}{2026}, pp. \bibinfo{pages}{1--7}.
  \DOIprefix\doi{10.1109/smartgridcomm69338.2026.11801086}.
\bibitem[{Oztop et~al.(2026)Oztop, Kulkarni, Zhao, Coskun, and
  Konate}]{oztop2026practical}
\bibinfo{author}{B.~Oztop}, \bibinfo{author}{D.~Kulkarni},
  \bibinfo{author}{Z.~Zhao}, \bibinfo{author}{A.~K. Coskun},
  \bibinfo{author}{K.~Konate}, \bibinfo{title}{A practical two-stage framework
  for {GPU} resource and power prediction in heterogeneous {HPC} systems},
  \bibinfo{year}{2026}. \DOIprefix\doi{10.48550/arXiv.2604.02158}.
  \href{http://arxiv.org/abs/2604.02158}{{\tt arXiv:2604.02158}}.
\bibitem[{Newkirk et~al.(2025)Newkirk, Fernandez, Koomey, Latif, Strubell,
  Shehabi, and Samaras}]{newkirk2025empirically}
\bibinfo{author}{A.~C. Newkirk}, \bibinfo{author}{J.~Fernandez},
  \bibinfo{author}{J.~Koomey}, \bibinfo{author}{I.~Latif},
  \bibinfo{author}{E.~Strubell}, \bibinfo{author}{A.~Shehabi},
  \bibinfo{author}{C.~Samaras},
\newblock \bibinfo{title}{Empirically-calibrated {H100} node power models for
  accurate {AI} training energy estimation},
\newblock \bibinfo{journal}{Environmental Research: Energy} \bibinfo{volume}{2}
  (\bibinfo{year}{2025}) \bibinfo{pages}{045016}.
  \DOIprefix\doi{10.1088/2753-3751/ae2486}, \bibinfo{note}{dataset at
  kilthub.cmu.edu}.
\bibitem[{Ansari et~al.(2024)Ansari, Stella, Turkmen, Zhang, Mercado, Shen,
  Shchur, Rangapuram, Pineda~Arango, Kapoor, Zschiegner, Maddix, Wang, Mahoney,
  Torkkola, Wilson, Bohlke-Schneider, and Wang}]{ansari2024chronos}
\bibinfo{author}{A.~F. Ansari}, \bibinfo{author}{L.~Stella},
  \bibinfo{author}{C.~Turkmen}, \bibinfo{author}{X.~Zhang},
  \bibinfo{author}{P.~Mercado}, \bibinfo{author}{H.~Shen},
  \bibinfo{author}{O.~Shchur}, \bibinfo{author}{S.~S. Rangapuram},
  \bibinfo{author}{S.~Pineda~Arango}, \bibinfo{author}{S.~Kapoor},
  \bibinfo{author}{J.~Zschiegner}, \bibinfo{author}{D.~C. Maddix},
  \bibinfo{author}{H.~Wang}, \bibinfo{author}{M.~W. Mahoney},
  \bibinfo{author}{K.~Torkkola}, \bibinfo{author}{A.~G. Wilson},
  \bibinfo{author}{M.~Bohlke-Schneider}, \bibinfo{author}{Y.~Wang},
\newblock \bibinfo{title}{Chronos: Learning the language of time series},
\newblock \bibinfo{journal}{Transactions on Machine Learning Research}
  (\bibinfo{year}{2024}).
\bibitem[{Das et~al.(2024)Das, Kong, Sen, and Zhou}]{das2023timesfm}
\bibinfo{author}{A.~Das}, \bibinfo{author}{W.~Kong}, \bibinfo{author}{R.~Sen},
  \bibinfo{author}{Y.~Zhou},
\newblock \bibinfo{title}{A decoder-only foundation model for time-series
  forecasting},
\newblock in: \bibinfo{booktitle}{Proceedings of the 41st International
  Conference on Machine Learning}, volume \bibinfo{volume}{235} of
  \textit{\bibinfo{series}{Proceedings of Machine Learning Research}},
  \bibinfo{year}{2024}, pp. \bibinfo{pages}{10148--10167}.
\bibitem[{Woo et~al.(2024)Woo, Liu, Kumar, Xiong, Savarese, and
  Sahoo}]{woo2024moirai}
\bibinfo{author}{G.~Woo}, \bibinfo{author}{C.~Liu}, \bibinfo{author}{A.~Kumar},
  \bibinfo{author}{C.~Xiong}, \bibinfo{author}{S.~Savarese},
  \bibinfo{author}{D.~Sahoo},
\newblock \bibinfo{title}{Unified training of universal time series forecasting
  transformers},
\newblock in: \bibinfo{booktitle}{Proceedings of the 41st International
  Conference on Machine Learning}, volume \bibinfo{volume}{235} of
  \textit{\bibinfo{series}{Proceedings of Machine Learning Research}},
  \bibinfo{year}{2024}, pp. \bibinfo{pages}{53140--53164}.
\bibitem[{Auer et~al.(2025)Auer, Podest, Klotz, B{\"o}ck, Klambauer, and
  Hochreiter}]{auer2025tirex}
\bibinfo{author}{A.~Auer}, \bibinfo{author}{P.~Podest},
  \bibinfo{author}{D.~Klotz}, \bibinfo{author}{S.~B{\"o}ck},
  \bibinfo{author}{G.~Klambauer}, \bibinfo{author}{S.~Hochreiter},
\newblock \bibinfo{title}{{TiRex}: Zero-shot forecasting across long and short
  horizons with enhanced in-context learning},
\newblock in: \bibinfo{booktitle}{Advances in Neural Information Processing
  Systems 38}, \bibinfo{year}{2025}, pp. \bibinfo{pages}{64179--64230}.
  \DOIprefix\doi{10.52202/085713-1929}.
\bibitem[{Liao et~al.(2026)Liao, Zhang, Yang, Jia, Rehtanz, Fang, and
  Port{\'e}-Agel}]{liao2024zeroshot}
\bibinfo{author}{W.~Liao}, \bibinfo{author}{C.~Zhang},
  \bibinfo{author}{Z.~Yang}, \bibinfo{author}{M.~Jia},
  \bibinfo{author}{C.~Rehtanz}, \bibinfo{author}{J.~Fang},
  \bibinfo{author}{F.~Port{\'e}-Agel},
\newblock \bibinfo{title}{Zero and few shot load forecasting with large
  language models},
\newblock \bibinfo{journal}{International Journal of Electrical Power \& Energy
  Systems} \bibinfo{volume}{177} (\bibinfo{year}{2026})
  \bibinfo{pages}{111792}. \DOIprefix\doi{10.1016/j.ijepes.2026.111792}.
\bibitem[{Meyer et~al.(2025)Meyer, Zapata~Gonzalez, Kaltenpoth, and
  M{\"u}ller}]{meyer2025household}
\bibinfo{author}{M.~Meyer}, \bibinfo{author}{D.~Zapata~Gonzalez},
  \bibinfo{author}{S.~Kaltenpoth}, \bibinfo{author}{O.~M{\"u}ller},
\newblock \bibinfo{title}{Benchmarking time series foundation models for
  short-term household electricity load forecasting},
\newblock \bibinfo{journal}{IEEE Access} \bibinfo{volume}{13}
  (\bibinfo{year}{2025}) \bibinfo{pages}{218141--218153}.
  \DOIprefix\doi{10.1109/access.2025.3648056}.
\bibitem[{Simeone(2026)}]{simeone2026ercot}
\bibinfo{author}{L.~Simeone}, \bibinfo{title}{Time series foundation models for
  energy load forecasting on consumer hardware: A multi-dimensional zero-shot
  benchmark}, \bibinfo{year}{2026}. \DOIprefix\doi{10.48550/arXiv.2602.10848}.
  \href{http://arxiv.org/abs/2602.10848}{{\tt arXiv:2602.10848}}.
\bibitem[{Hu et~al.(2022)Hu, Shen, Wallis, Allen-Zhu, Li, Wang, Wang, and
  Chen}]{hu2022lora}
\bibinfo{author}{E.~J. Hu}, \bibinfo{author}{Y.~Shen},
  \bibinfo{author}{P.~Wallis}, \bibinfo{author}{Z.~Allen-Zhu},
  \bibinfo{author}{Y.~Li}, \bibinfo{author}{S.~Wang},
  \bibinfo{author}{L.~Wang}, \bibinfo{author}{W.~Chen},
\newblock \bibinfo{title}{{LoRA}: Low-rank adaptation of large language
  models},
\newblock in: \bibinfo{booktitle}{International Conference on Learning
  Representations}, \bibinfo{year}{2022}.
\bibitem[{Rasul et~al.(2023)Rasul, Ashok, Williams, Ghonia, Bhagwatkar,
  Khorasani, Bayazi, Adamopoulos, Riachi, Hassen, Bilo{\v{s}}, Garg, Schneider,
  Chapados, Drouin, Zantedeschi, Nevmyvaka, and Rish}]{rasul2023lagllama}
\bibinfo{author}{K.~Rasul}, \bibinfo{author}{A.~Ashok}, \bibinfo{author}{A.~R.
  Williams}, \bibinfo{author}{H.~Ghonia}, \bibinfo{author}{R.~Bhagwatkar},
  \bibinfo{author}{A.~Khorasani}, \bibinfo{author}{M.~J.~D. Bayazi},
  \bibinfo{author}{G.~Adamopoulos}, \bibinfo{author}{R.~Riachi},
  \bibinfo{author}{N.~Hassen}, \bibinfo{author}{M.~Bilo{\v{s}}},
  \bibinfo{author}{S.~Garg}, \bibinfo{author}{A.~Schneider},
  \bibinfo{author}{N.~Chapados}, \bibinfo{author}{A.~Drouin},
  \bibinfo{author}{V.~Zantedeschi}, \bibinfo{author}{Y.~Nevmyvaka},
  \bibinfo{author}{I.~Rish}, \bibinfo{title}{{Lag-Llama}: Towards foundation
  models for probabilistic time series forecasting}, \bibinfo{year}{2023}.
  \DOIprefix\doi{10.48550/arXiv.2310.08278}.
  \href{http://arxiv.org/abs/2310.08278}{{\tt arXiv:2310.08278}}.
\bibitem[{Park et~al.(2025)Park, Germain, Liu, Wang, Koike-Akino, Wichern,
  Azizan, Laughman, and Chakrabarty}]{park2025building}
\bibinfo{author}{Y.-J. Park}, \bibinfo{author}{F.~Germain},
  \bibinfo{author}{J.~Liu}, \bibinfo{author}{Y.~Wang},
  \bibinfo{author}{T.~Koike-Akino}, \bibinfo{author}{G.~Wichern},
  \bibinfo{author}{N.~Azizan}, \bibinfo{author}{C.~Laughman},
  \bibinfo{author}{A.~Chakrabarty},
\newblock \bibinfo{title}{Probabilistic forecasting for building energy systems
  using time-series foundation models},
\newblock \bibinfo{journal}{Energy and Buildings} \bibinfo{volume}{348}
  (\bibinfo{year}{2025}) \bibinfo{pages}{116446}.
  \DOIprefix\doi{10.1016/j.enbuild.2025.116446}.
\bibitem[{Li et~al.(2026)Li, Gao, and Li}]{li2026evcharging}
\bibinfo{author}{Y.~Li}, \bibinfo{author}{P.~Gao}, \bibinfo{author}{X.~Li},
\newblock \bibinfo{title}{Parameter-efficient fine-tuning of time-series
  foundation models for electric vehicle charging load forecasting},
\newblock \bibinfo{journal}{IEEE Access} \bibinfo{volume}{14}
  (\bibinfo{year}{2026}) \bibinfo{pages}{83852--83868}.
  \DOIprefix\doi{10.1109/access.2026.3697488}.
\bibitem[{Tan~Jerome and Simon(2026)}]{tanjerome2026breakeven}
\bibinfo{author}{N.~Tan~Jerome}, \bibinfo{author}{F.~Simon},
  \bibinfo{title}{When do foundation models pay off? a break-even analysis of
  pretrained time series forecasters}, \bibinfo{year}{2026}.
  \DOIprefix\doi{10.48550/arXiv.2607.04919}.
  \href{http://arxiv.org/abs/2607.04919}{{\tt arXiv:2607.04919}},
  \bibinfo{note}{accepted at IEEE ICDM 2026 Workshop LM4TED}.
\bibitem[{Wortsman et~al.(2022)Wortsman, Ilharco, Kim, Li, Kornblith, Roelofs,
  Lopes, Hajishirzi, Farhadi, Namkoong, and Schmidt}]{wortsman2022robust}
\bibinfo{author}{M.~Wortsman}, \bibinfo{author}{G.~Ilharco},
  \bibinfo{author}{J.~W. Kim}, \bibinfo{author}{M.~Li},
  \bibinfo{author}{S.~Kornblith}, \bibinfo{author}{R.~Roelofs},
  \bibinfo{author}{R.~G. Lopes}, \bibinfo{author}{H.~Hajishirzi},
  \bibinfo{author}{A.~Farhadi}, \bibinfo{author}{H.~Namkoong},
  \bibinfo{author}{L.~Schmidt},
\newblock \bibinfo{title}{Robust fine-tuning of zero-shot models},
\newblock in: \bibinfo{booktitle}{2022 IEEE/CVF Conference on Computer Vision
  and Pattern Recognition (CVPR)}, \bibinfo{year}{2022}, pp.
  \bibinfo{pages}{7949--7961}. \DOIprefix\doi{10.1109/cvpr52688.2022.00780}.
\bibitem[{Kim et~al.(2025)Kim, Kim, Mok, and Yoon}]{kim2025tafas}
\bibinfo{author}{H.~Kim}, \bibinfo{author}{S.~Kim}, \bibinfo{author}{J.~Mok},
  \bibinfo{author}{S.~Yoon},
\newblock \bibinfo{title}{Battling the non-stationarity in time series
  forecasting via test-time adaptation},
\newblock in: \bibinfo{booktitle}{Proceedings of the AAAI Conference on
  Artificial Intelligence}, volume~\bibinfo{volume}{39}, \bibinfo{year}{2025},
  pp. \bibinfo{pages}{17868--17876}. \DOIprefix\doi{10.1609/aaai.v39i17.33965}.
\bibitem[{Koenker and Bassett(1978)}]{koenker1978regression}
\bibinfo{author}{R.~Koenker}, \bibinfo{author}{G.~Bassett, Jr.},
\newblock \bibinfo{title}{Regression quantiles},
\newblock \bibinfo{journal}{Econometrica} \bibinfo{volume}{46}
  (\bibinfo{year}{1978}) \bibinfo{pages}{33--50}.
  \DOIprefix\doi{10.2307/1913643}.
\bibitem[{Ansari et~al.(2025)Ansari, Shchur, K{\"u}ken, Auer, Han, Mercado,
  Rangapuram, Shen, Stella, Zhang, Goswami, Kapoor, Maddix, Guerron, Hu, Yin,
  Erickson, Desai, Wang, Rangwala, Karypis, Wang, and
  Bohlke-Schneider}]{ansari2025chronos2}
\bibinfo{author}{A.~F. Ansari}, \bibinfo{author}{O.~Shchur},
  \bibinfo{author}{J.~K{\"u}ken}, \bibinfo{author}{A.~Auer},
  \bibinfo{author}{B.~Han}, \bibinfo{author}{P.~Mercado},
  \bibinfo{author}{S.~S. Rangapuram}, \bibinfo{author}{H.~Shen},
  \bibinfo{author}{L.~Stella}, \bibinfo{author}{X.~Zhang},
  \bibinfo{author}{M.~Goswami}, \bibinfo{author}{S.~Kapoor},
  \bibinfo{author}{D.~C. Maddix}, \bibinfo{author}{P.~Guerron},
  \bibinfo{author}{T.~Hu}, \bibinfo{author}{J.~Yin},
  \bibinfo{author}{N.~Erickson}, \bibinfo{author}{P.~M. Desai},
  \bibinfo{author}{H.~Wang}, \bibinfo{author}{H.~Rangwala},
  \bibinfo{author}{G.~Karypis}, \bibinfo{author}{Y.~Wang},
  \bibinfo{author}{M.~Bohlke-Schneider}, \bibinfo{title}{{Chronos-2}: From
  univariate to universal forecasting}, \bibinfo{year}{2025}.
  \DOIprefix\doi{10.48550/arXiv.2510.15821}.
  \href{http://arxiv.org/abs/2510.15821}{{\tt arXiv:2510.15821}}.
\bibitem[{Loshchilov and Hutter(2019)}]{loshchilov2019adamw}
\bibinfo{author}{I.~Loshchilov}, \bibinfo{author}{F.~Hutter},
\newblock \bibinfo{title}{Decoupled weight decay regularization},
\newblock in: \bibinfo{booktitle}{International Conference on Learning
  Representations (ICLR)}, \bibinfo{year}{2019}.
  \href{http://arxiv.org/abs/1711.05101}{{\tt arXiv:1711.05101}}.
\bibitem[{Cesa-Bianchi and Lugosi(2006)}]{cesabianchi2006prediction}
\bibinfo{author}{N.~Cesa-Bianchi}, \bibinfo{author}{G.~Lugosi},
  \bibinfo{title}{Prediction, Learning, and Games},
  \bibinfo{publisher}{Cambridge University Press},
  \bibinfo{address}{Cambridge}, \bibinfo{year}{2006}.
  \DOIprefix\doi{10.1017/CBO9780511546921}.
\bibitem[{Vercellino et~al.(2026)Vercellino, Willard, Campos, da~Silva~Pereira,
  Hull, Selensky, and Mueller}]{vercellino2026dataset}
\bibinfo{author}{R.~Vercellino}, \bibinfo{author}{J.~Willard},
  \bibinfo{author}{G.~Campos}, \bibinfo{author}{W.~da~Silva~Pereira},
  \bibinfo{author}{O.~Hull}, \bibinfo{author}{M.~Selensky},
  \bibinfo{author}{J.~Mueller}, \bibinfo{title}{[dataset] {Dataset of
  Generative AI Workload Power Profiles}}, \bibinfo{howpublished}{National
  Laboratory of the Rockies}, \bibinfo{year}{2026}.
  \DOIprefix\doi{10.7799/3025227}.
\bibitem[{Cho et~al.(2014)Cho, van Merri{\"e}nboer, Gulcehre, Bahdanau,
  Bougares, Schwenk, and Bengio}]{cho2014gru}
\bibinfo{author}{K.~Cho}, \bibinfo{author}{B.~van Merri{\"e}nboer},
  \bibinfo{author}{C.~Gulcehre}, \bibinfo{author}{D.~Bahdanau},
  \bibinfo{author}{F.~Bougares}, \bibinfo{author}{H.~Schwenk},
  \bibinfo{author}{Y.~Bengio},
\newblock \bibinfo{title}{Learning phrase representations using {RNN}
  encoder-decoder for statistical machine translation},
\newblock in: \bibinfo{booktitle}{Proceedings of the 2014 Conference on
  Empirical Methods in Natural Language Processing (EMNLP)},
  \bibinfo{year}{2014}. \DOIprefix\doi{10.3115/v1/d14-1179}.
  \href{http://arxiv.org/abs/1406.1078}{{\tt arXiv:1406.1078}}.
\bibitem[{Hochreiter and Schmidhuber(1997)}]{hochreiter1997lstm}
\bibinfo{author}{S.~Hochreiter}, \bibinfo{author}{J.~Schmidhuber},
\newblock \bibinfo{title}{Long short-term memory},
\newblock \bibinfo{journal}{Neural Computation} \bibinfo{volume}{9}
  (\bibinfo{year}{1997}) \bibinfo{pages}{1735--1780}.
  \DOIprefix\doi{10.1162/neco.1997.9.8.1735}.
\bibitem[{Bai et~al.(2018)Bai, Kolter, and Koltun}]{bai2018tcn}
\bibinfo{author}{S.~Bai}, \bibinfo{author}{J.~Z. Kolter},
  \bibinfo{author}{V.~Koltun}, \bibinfo{title}{An empirical evaluation of
  generic convolutional and recurrent networks for sequence modeling},
  \bibinfo{year}{2018}. \DOIprefix\doi{10.48550/arXiv.1803.01271}.
  \href{http://arxiv.org/abs/1803.01271}{{\tt arXiv:1803.01271}}.
\bibitem[{Zeng et~al.(2023)Zeng, Chen, Zhang, and Xu}]{zeng2022dlinear}
\bibinfo{author}{A.~Zeng}, \bibinfo{author}{M.~Chen},
  \bibinfo{author}{L.~Zhang}, \bibinfo{author}{Q.~Xu},
\newblock \bibinfo{title}{Are transformers effective for time series
  forecasting?},
\newblock in: \bibinfo{booktitle}{Proceedings of the AAAI Conference on
  Artificial Intelligence}, volume~\bibinfo{volume}{37}, \bibinfo{year}{2023},
  pp. \bibinfo{pages}{11121--11128}. \DOIprefix\doi{10.1609/aaai.v37i9.26317}.
\bibitem[{Nie et~al.(2023)Nie, Nguyen, Sinthong, and
  Kalagnanam}]{nie2023patchtst}
\bibinfo{author}{Y.~Nie}, \bibinfo{author}{N.~H. Nguyen},
  \bibinfo{author}{P.~Sinthong}, \bibinfo{author}{J.~Kalagnanam},
\newblock \bibinfo{title}{A time series is worth 64 words: Long-term
  forecasting with transformers},
\newblock in: \bibinfo{booktitle}{International Conference on Learning
  Representations (ICLR)}, \bibinfo{year}{2023}.
  \href{http://arxiv.org/abs/2211.14730}{{\tt arXiv:2211.14730}}.
\bibitem[{Romano et~al.(2019)Romano, Patterson, and Cand{\`e}s}]{romano2019cqr}
\bibinfo{author}{Y.~Romano}, \bibinfo{author}{E.~Patterson},
  \bibinfo{author}{E.~J. Cand{\`e}s},
\newblock \bibinfo{title}{Conformalized quantile regression},
\newblock in: \bibinfo{booktitle}{Advances in Neural Information Processing
  Systems}, volume~\bibinfo{volume}{32}, \bibinfo{year}{2019}.
\bibitem[{Mattson et~al.(2020)Mattson, Cheng, Coleman, Diamos, Micikevicius,
  Patterson, Tang, Wei, Bailis, Bittorf et~al.}]{mattson2020mlperf}
\bibinfo{author}{P.~Mattson}, \bibinfo{author}{C.~Cheng},
  \bibinfo{author}{C.~Coleman}, \bibinfo{author}{G.~Diamos},
  \bibinfo{author}{P.~Micikevicius}, \bibinfo{author}{D.~Patterson},
  \bibinfo{author}{H.~Tang}, \bibinfo{author}{G.-Y. Wei},
  \bibinfo{author}{P.~Bailis}, \bibinfo{author}{V.~Bittorf}, et~al.,
\newblock \bibinfo{title}{{MLPerf} training benchmark},
\newblock in: \bibinfo{booktitle}{Proceedings of Machine Learning and Systems
  (MLSys)}, \bibinfo{year}{2020}. \href{http://arxiv.org/abs/1910.01500}{{\tt
  arXiv:1910.01500}}.
\bibitem[{Tschand et~al.(2025)Tschand, Rajan, Idgunji, Ghosh, Holleman, Kiraly,
  Ambalkar, Borkar, Chukka, Cockrell, Curtis, Fursin, Hodak, Kassa, Lokhmotov,
  Miskovic, Pan, Manmathan, Raymond, John, Suresh, Taubitz, Zhan, Wasson,
  Kanter, and Reddi}]{tschand2024mlperf}
\bibinfo{author}{A.~Tschand}, \bibinfo{author}{A.~T.~R. Rajan},
  \bibinfo{author}{S.~Idgunji}, \bibinfo{author}{A.~Ghosh},
  \bibinfo{author}{J.~Holleman}, \bibinfo{author}{C.~Kiraly},
  \bibinfo{author}{P.~Ambalkar}, \bibinfo{author}{R.~Borkar},
  \bibinfo{author}{R.~Chukka}, \bibinfo{author}{T.~Cockrell},
  \bibinfo{author}{O.~Curtis}, \bibinfo{author}{G.~Fursin},
  \bibinfo{author}{M.~Hodak}, \bibinfo{author}{H.~Kassa},
  \bibinfo{author}{A.~Lokhmotov}, \bibinfo{author}{D.~Miskovic},
  \bibinfo{author}{Y.~Pan}, \bibinfo{author}{M.~P. Manmathan},
  \bibinfo{author}{L.~Raymond}, \bibinfo{author}{T.~S. John},
  \bibinfo{author}{A.~Suresh}, \bibinfo{author}{R.~Taubitz},
  \bibinfo{author}{S.~Zhan}, \bibinfo{author}{S.~Wasson},
  \bibinfo{author}{D.~Kanter}, \bibinfo{author}{V.~J. Reddi},
\newblock \bibinfo{title}{{MLPerf} power: Benchmarking the energy efficiency of
  machine learning systems from $\mu${W}atts to {MW}atts for sustainable {AI}},
\newblock in: \bibinfo{booktitle}{2025 IEEE International Symposium on High
  Performance Computer Architecture (HPCA)}, \bibinfo{year}{2025}, pp.
  \bibinfo{pages}{1201--1216}. \DOIprefix\doi{10.1109/hpca61900.2025.00092}.

\end{thebibliography}
\end{document}